\documentclass[notitlepage,a4paper,aps,prd,onecolumn,superscriptaddress,nofootinbib,groupedaddress]{revtex4}

\usepackage{amsmath,comment}
\usepackage{amsfonts,color}
\usepackage{amsthm}
\usepackage{graphicx}
\usepackage{pdfpages}
\usepackage{empheq}
\usepackage{amssymb,float}
\usepackage{physics}
\usepackage{dsfont}
\usepackage{booktabs,multirow}
\usepackage{titlesec}
\titleformat{\paragraph}
{\normalfont\normalsize\bfseries}{\theparagraph}{1em}{}
\titlespacing*{\paragraph}
{0pt}{3.25ex plus 1ex minus .2ex}{1.5ex plus .2ex}
\usepackage{mathrsfs,bm}
\usepackage[none]{hyphenat}
\usepackage[utf8]{inputenc}
\allowdisplaybreaks
\usepackage{hyperref}
\hypersetup{
    pdftitle={Magnetic screening in static equilibria of three nonextremal black holes},
    pdfauthor={Sebastian Bahamonde},
    colorlinks=true,
    linkcolor=blue,
    filecolor=magenta,
    citecolor=blue,
    urlcolor=blue
}
\usepackage{enumitem}
\usepackage{tikz}
\usetikzlibrary{shapes.geometric,arrows.meta,arrows}

\renewcommand{\dd}{\mathrm{d}}
\newcommand{\del}{\delta}

\newcommand{\C}{\mathsf{C}}

\makeatletter
\renewcommand{\appendix@toc}{%
  \let\original@toc@section\l@f@section
  \def\l@f@section{%
    \original@toc@section
    \def\numberline####1{%
      \@if@empty{####1}{\numberline@@sections{}}%
        {\numberline@@sections{Appendix~####1}}%
    }%
  }%
}
\makeatother

\begin{document}
\title{Magnetic screening in static equilibria of three nonextremal black holes}

\author{Sebastian Bahamonde}
\email{sbahamondebeltran@gmail.com}
\affiliation{Cosmology, Gravity, and Astroparticle Physics Group, Center for Theoretical Physics of the Universe,
Institute for Basic Science (IBS), Daejeon, 34126, Korea.}
\begin{abstract}
We find new exact static solutions of the Einstein--Maxwell equations describing three nonextremal black holes in equilibrium in an external magnetic field. The solutions are obtained in closed algebraic form and describe two black holes with opposite magnetic charges surrounding a magnetically neutral one. We show that the external field can remove the conical singularities between the black holes while all three horizons have the same temperature. We find configurations for which the net magnetic flux through each hemisphere of the central horizon vanishes, while the average magnitude of the normal magnetic field on the horizon is more than $99.97\%$ smaller than in a Schwarzschild--Melvin black hole with the same horizon area and external magnetic field. Despite this strong magnetic screening, the central horizon remains nonextremal and nearly spherical. We also derive the first law and the Smarr relation, including the work associated with the external magnetic field. Furthermore, we find two equilibria with the same coordinate separation between the black holes but different thermodynamic properties. We show that one of these configurations locally maximises the total entropy, whereas the other locally minimises it, in the reflection-symmetric microcanonical ensemble.
\end{abstract}
\maketitle
\setcounter{tocdepth}{2}

\section{Introduction}\label{sec:intro}

The geometry and electromagnetic field of a black hole may be considerably modified by the presence of other compact objects or external fields~\cite{Geroch:1982bv,Fairhurst:2000xh}. When several black holes are present, a further difficulty arises even before studying these effects: their mutual attraction generally prevents them from forming a static configuration in the absence of an additional force. Exact solutions describing black holes in equilibrium are particularly useful in this regard, since they allow us to separate the effects of the interactions between the black holes from those associated with their relative motion.

The difficulty in constructing such solutions can be understood from the static and axisymmetric solutions of Weyl~\cite{Weyl:1917rtf,Bach:1922lav,Israel:1964mgs}. In Weyl coordinates, each nonextremal horizon is represented by a finite interval of the symmetry axis, and the intervals between the horizons generally contain conical singularities corresponding to struts that keep the black holes apart. An important exception is the Majumdar--Papapetrou solution~\cite{Majumdar:1947eu,Papaetrou:1947ib,Hartle:1972ya}, where the gravitational attraction between extremal black holes is compensated by their electromagnetic repulsion. Configurations of this type can contain an arbitrary number of black holes and have recently been used to study the shadows of three black holes~\cite{Li:2025jfq}. Under the usual regularity assumptions, static and asymptotically flat electrovacuum solutions with disconnected horizons belong to the Majumdar--Papapetrou family~\cite{Chrusciel:2006pc}. More recently, this result has been extended to stationary and axisymmetric electrovacuum space-times under additional assumptions, including analyticity at the axes~\cite{Han:2026tra}. Hence, in order to construct regular static configurations of several black holes at nonzero temperature, it is natural to consider space-times that are not asymptotically flat.

One way of keeping the black holes in equilibrium is to introduce an external magnetic field. The study of magnetic dipoles and black diholes led to exact solutions describing two oppositely charged black holes, for which the external magnetic field can compensate both the gravitational and electromagnetic attraction~\cite{Bonnor1966,Emparan:1999au,Emparan:2001bb,Manko:2008gb}. In particular, nonextremal diholes provide an alternative to the equilibrium mechanism of the Majumdar--Papapetrou solution. The interaction force between two charged black holes in the absence of external fields can also be studied using the double--Reissner--Nordstr\"om solution~\cite{Manko:2007hi}. Another possibility is to introduce an external gravitational field, whose multipole moments can be chosen to remove the conical singularities of a configuration of several black holes~\cite{Astorino:2021dju,Astorino:2021boj}. Infinite arrays of extremal black holes with alternating charges and no struts were constructed in Ref.~\cite{Jones:2004rg}. More recently, finite arrays of black holes with alternating charges were constructed in Ref.~\cite{Dulac:2024cso}. Although their temperatures can become nearly equal for a large number of black holes, struts are still required to keep them apart.

Apart from providing a mechanism for equilibrium, magnetic fields can considerably modify the properties of black hole horizons. These effects have been studied extensively in the test-field approximation~\cite{Wald:1974np,King:1975tt,BicakDvorak1976,BicakJanis1985}. When the gravitational effects of the electromagnetic field are taken into account, the Melvin universe~\cite{Melvin:1963qx} and its black hole extensions obtained by means of the Harrison transformation~\cite{Harrison:1968wue,Ernst:1976mzr,Ernst:1976bsr} provide exact solutions for studying the interaction between black holes and external magnetic fields. In particular, these solutions have been used to study the deformation of the horizon and the magnetic flux through it~\cite{Wild:1980zz,Ortaggio:2004kr,Kunz:2017mfe}, as well as the propagation of light in strong magnetic fields~\cite{Junior:2021dyw}. A particularly interesting phenomenon is the expulsion of magnetic flux from extremal black holes~\cite{Bicak:2015lxa,Gurlebeck:2017yce,Gurlebeck:2018smy}. However, the net magnetic flux through a horizon can also vanish due to the cancellation of contributions with opposite signs~\cite{KarasBudinova,Hong:2026hsa}. In the test-field approximation, the effects of external magnetic fields on static black hole binaries were investigated in Ref.~\cite{Rodriguez:2017ncy}, while the suppression of magnetic flux through a Schwarzschild horizon due to the superposition of magnetic fields was recently studied in Ref.~\cite{Zhakipova:2026hac}. This raises the question of whether the presence of other black holes can strongly suppress the magnetic field on a nonextremal horizon when the gravitational effects of the electromagnetic field are fully taken into account.

To investigate this question, we consider a magnetically neutral black hole located between two black holes with opposite magnetic charges. This configuration is motivated by the fact that an external magnetic field directed along the symmetry axis can exert forces in opposite directions on the two charged black holes. Moreover, the magnetic field produced by these black holes in the region between them opposes the external field. Thus, the same external field that keeps the black holes in equilibrium may also compensate the magnetic field produced by their charges on the central horizon. Since the Einstein--Maxwell equations are nonlinear, it is not clear whether these two effects can occur simultaneously.

To construct such configurations, we employ the Ernst formulation of the Einstein--Maxwell equations~\cite{Ernst:1967wx,Ernst:1967by} and its algebraic reconstruction methods~\cite{Belinsky:1971nt,MankoSibgatullin1993,Ruiz:1995uh,Ernst:2006yg,Hennig:2020neg}. We first construct an electrostatic solution by prescribing the locations of the three horizons and choosing rational Ernst potentials on the symmetry axis that satisfy the reflection symmetry of the configuration. The corresponding general electrostatic multi-soliton family was studied in Ref.~\cite{10.1088/0264-9381/15/10/013}. We obtain the metric and electromagnetic potential in terms of determinants that depend explicitly on the parameters of the solution and the distances to the horizon endpoints. Using electromagnetic duality, we obtain a magnetostatic solution, to which we apply a Harrison transformation to introduce an external magnetic field. Due to reflection symmetry, the conditions for removing the two struts coincide and determine the strength of the external magnetic field. We then use the remaining parameters of the solution to impose equality of the temperatures of the three black holes and vanishing net magnetic flux through each hemisphere of the central horizon.

We find regular configurations for which these conditions are satisfied simultaneously. In particular, the average magnitude of the normal magnetic field on the central horizon can be more than $99.97\%$ smaller than in a Schwarzschild--Melvin black hole with the same horizon area and external magnetic field. Despite this strong suppression of the magnetic field, the central horizon is nonextremal and nearly spherical. We also investigate how the magnetic screening depends on the separation between the black holes and find two branches of equilibria that meet at two distinct turning points.

Finally, the possibility of having three black holes at the same temperature motivates the study of their thermodynamic properties. For this purpose, we derive the first law and the Smarr relation, taking into account the individual magnetic charges of the black holes and the work associated with variations of the external magnetic field. In this regard, the thermodynamics of interacting black holes~\cite{Tomimatsu:1984pw,Costa:2000kf,Herdeiro:2009vd,Clement:2017otx,Clement:2019ghi,Krtous:2019fpo,Gregory:2020mmi,Clement:2023xvq,Han:2026omu} and magnetised black holes~\cite{Radu:2002pn,Gibbons:2013dna,Astorino:2016hls} is particularly relevant. We find two equilibria with the same coordinate separation between the black holes but different thermodynamic properties. In the reflection-symmetric microcanonical ensemble, one of these configurations locally maximises the total entropy, whereas the other locally minimises it.

The paper is organised as follows. In Sec.~\ref{sec:construction}, we derive the solutions and study their equilibrium and regularity conditions. In Sec.~\ref{sec:screening}, we investigate the magnetic field and intrinsic geometry of the central horizon and how magnetic screening depends on the separation between the black holes. In Sec.~\ref{sec:thermo}, we study the thermodynamics of the solutions and the extrema of their total entropy. Finally, we present our conclusions in Sec.~\ref{sec:conclusions}. Further details of the calculations are given in the appendices. Throughout this work, we use the metric signature $(-,+,+,+)$ and retain Newton's constant $G$.

\section{Einstein--Maxwell solution and magnetic balance}\label{sec:construction}
In this section, we construct the three-black-hole configuration
described above. To do so, we first employ the Ernst
formalism to obtain an asymptotically flat magnetostatic solution
and then apply a Harrison transformation to introduce an external
magnetic field. We subsequently determine the conditions under
which the three black holes are in mechanical and thermal
equilibrium and study the regularity of the resulting space-time.

\subsection{Metric and Maxwell field}
The action of Einstein--Maxwell theory in four dimensions is given by
\begin{equation}
 S=\frac{1}{16\pi G}\int\dd^4x\sqrt{-g}
 \left(R-F_{\mu\nu}F^{\mu\nu}\right),
 \qquad F_{\mu\nu}=\partial_\mu A_\nu-\partial_\nu A_\mu\,.
 \label{eq:action}
\end{equation}
The corresponding field equations are
\begin{align}
 R_{\mu\nu}&=2\left(F_{\mu\alpha}F_\nu{}^\alpha
 -\frac14g_{\mu\nu}F_{\alpha\beta}F^{\alpha\beta}\right),\\
 \nabla_\mu F^{\mu\nu}&=0\,.
 \label{eq:EM}
\end{align}
We seek a static and axisymmetric configuration with a purely magnetic
Maxwell field. In canonical Weyl coordinates $(t,\rho,z,\phi)$, the two
Killing vectors are $\partial_t$ and $\partial_\phi$, and the general
magnetostatic ansatz can be written as
\begin{equation}
 \dd s^2=-e^{2U(\rho,z)}\dd t^2
 +e^{-2U(\rho,z)}\left[
 e^{2k(\rho,z)}(\dd\rho^2+\dd z^2)+\rho^2\dd\phi^2\right],
 \label{eq:weylansatz}
\end{equation}
where the azimuthal coordinate $\phi$ has period $2\pi$.
Since we are interested in purely magnetic configurations, we adopt the following ansatz for the electromagnetic potential:
\begin{equation}
 A_\mu=(0,0,0,A_\phi(\rho,z))\,.
 \label{eq:magneticansatz}
\end{equation}
The three functions $U(\rho,z)$, $k(\rho,z)$ and $A_\phi(\rho,z)$ have to be determined from the field equations. The independent nonvanishing components of the electromagnetic field strength tensor are
\begin{equation}
 F_{\rho\phi}=\partial_\rho A_\phi,\qquad
 F_{z\phi}=\partial_z A_\phi\,.
 \label{eq:physicalF}
\end{equation}
Substituting Eqs.~\eqref{eq:weylansatz} and
\eqref{eq:magneticansatz} into the Einstein--Maxwell equations
reduces the problem to
\begin{align}
 U_{,\rho\rho}+U_{,zz}+\frac{U_{,\rho}}{\rho}
 &=\frac{e^{2U}}{\rho^2}
 \left(A_{\phi,\rho}^2+A_{\phi,z}^2\right),
 \label{eq:reducedU}\\
 A_{\phi,\rho\rho}+A_{\phi,zz}-\frac{A_{\phi,\rho}}{\rho}
 &=-2\left(U_{,\rho}A_{\phi,\rho}
 +U_{,z}A_{\phi,z}\right),
 \label{eq:reducedMaxwell}
\end{align}
together with the first-order equations
\begin{align}
 k_{,\rho}&=\rho\left(U_{,\rho}^2-U_{,z}^2\right)
 +\frac{e^{2U}}{\rho}\left(A_{\phi,\rho}^2-A_{\phi,z}^2\right),
 \label{eq:reducedkrho}\\
 k_{,z}&=2\rho U_{,\rho}U_{,z}
 +\frac{2e^{2U}}{\rho}A_{\phi,\rho}A_{\phi,z}\,.
 \label{eq:reducedkz}
\end{align}
The integrability condition of the last two equations follows from the equations for $U$ and $A_\phi$. Hence, once these two functions are known, $k$ is determined up to an additive constant.

\subsection{Algebraic construction of the three-black-hole solution}

We first construct an asymptotically flat solution, which will serve as the seed for the solution in the external magnetic field. To do so, it is convenient to consider an electrostatic field with $A_t=\Phi(\rho,z)$ and subsequently obtain the magnetic solution by electromagnetic duality. The latter leaves the energy-momentum tensor, and hence the metric, unchanged. For the electrostatic problem the two real Ernst potentials are defined as~\cite{rnst:1967wx,Ernst:1967by,Barrientos:2023dlf}
\begin{equation}
 \mathcal E=e^{2U}-\Phi^2,\qquad \Phi=A_t.
\end{equation}
Thus, the temporal component of the metric is recovered from $-g_{tt}=\mathcal E+\Phi^2$. In terms of these potentials the Einstein--Maxwell equations can be written as
\begin{align}
 (\mathcal E+\Phi^2)
 \left(\mathcal E_{,\rho\rho}+\mathcal E_{,zz}
 +\frac{\mathcal E_{,\rho}}{\rho}\right)
 &=\mathcal E_{,\rho}^2+\mathcal E_{,z}^2
 +2\Phi\left(\Phi_{,\rho}\mathcal E_{,\rho}
 +\Phi_{,z}\mathcal E_{,z}\right),\\
 (\mathcal E+\Phi^2)
 \left(\Phi_{,\rho\rho}+\Phi_{,zz}
 +\frac{\Phi_{,\rho}}{\rho}\right)
 &=\mathcal E_{,\rho}\Phi_{,\rho}
 +\mathcal E_{,z}\Phi_{,z}
 +2\Phi\left(\Phi_{,\rho}^2+\Phi_{,z}^2\right).
\end{align}
Once the potentials $\mathcal E$ and $\Phi$ are known, the metric function $k$ follows from the corresponding first-order equations. The advantage of the Ernst formulation is that solutions of these coupled nonlinear equations can be constructed by specifying the potentials on the upper part of the symmetry axis~\cite{MankoSibgatullin1993,Ruiz:1995uh}. We shall therefore first determine the axis potentials describing our three-black-hole configuration and then reconstruct the metric and electromagnetic field away from the axis.

For the three black holes, we choose finite intervals (rods) on the axis $\rho=0$, with half-lengths $(a,c,a)$ and centres at $z=(-d,0,d)$. Reflection symmetry about $z=0$ relates the two outer black holes. In order for the three rods to be disconnected, we require $a,c>0$ and $d>a+c$. Here $d$ is the separation in the Weyl coordinate $z$ between the centre of the central rod and that of either outer rod.

\begin{figure}[t]
\centering
\includegraphics[width=0.96\textwidth]{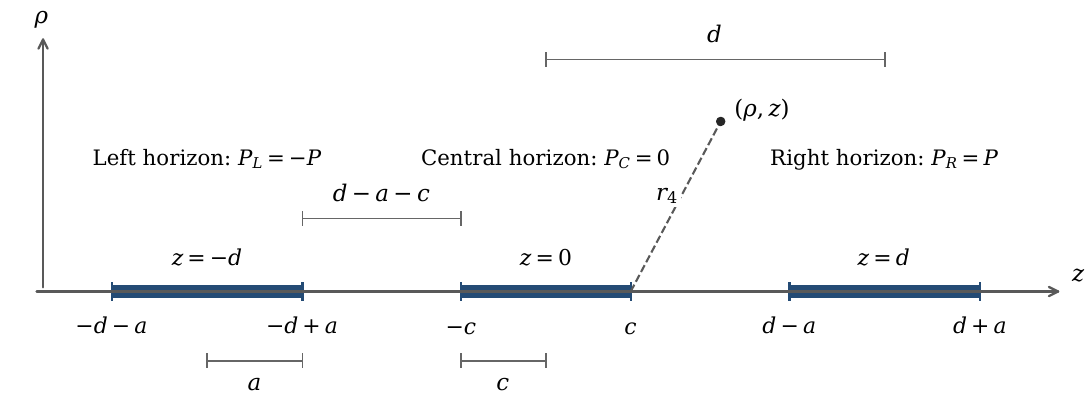}
\caption{Configuration of the three black holes in the $(\rho,z)$ plane. The thick intervals represent the horizon rods, while the thin segments correspond to the ordinary parts of the axis. The magnetic charges are those of the balanced solution. The distance $r_4$ from an exterior point to the corresponding rod endpoint is indicated. The lengths $a,c,d$ are defined in Weyl coordinates.}
\label{fig:weylgeometry}
\end{figure}

The endpoints of the three rods along the $z$-axis are given by
\begin{equation}
 \begin{aligned}
  \alpha_1&=-d-a,\quad \alpha_2=-d+a,\quad
  \alpha_3=-c,  \quad \alpha_4=c,\quad
  \alpha_5=d-a,\quad \alpha_6=d+a.
 \end{aligned}
 \label{eq:endpoints}
\end{equation}
The left, central and right black holes occupy the intervals $[-d-a,-d+a]$, $[-c,c]$ and $[d-a,d+a]$, respectively. As illustrated in Fig.~\ref{fig:weylgeometry}, the three rods are separated by two segments of the symmetry axis, each of coordinate length $d-a-c$, which in general differs from its proper length. On each rod, $z$ parametrises the polar direction of the horizon and $\phi$ is the azimuthal coordinate. We will show in Sec.~\ref{sec:thermal} that the three rods indeed correspond to regular and nondegenerate horizons.

To motivate our choice of axis potentials, let us first consider the corresponding configuration of three black holes in vacuum. For a Schwarzschild black hole of mass parameter $m$ centred at $z=z_0$, one can introduce the Weyl coordinates through $\rho=\sqrt{r(r-2m)}\sin\theta$ and $z=z_0+(r-m)\cos\theta$. On the upper part of the axis, one has $r=z-z_0+m$, and hence the Schwarzschild Ernst potential takes the form $(z-z_0-m)/(z-z_0+m)$. In vacuum, the equation for $U$ reduces to the Laplace equation, so that the three potentials $U$ associated with the rods can be added~\cite{Weyl:1917rtf,Bach:1922lav,Israel:1964mgs}. Since $\mathcal E=e^{2U}$ in vacuum, this gives
\begin{equation}
 \left.\mathcal E_{\rm ax}(z)\right|_{\Phi=0}
 =\frac{z+d-a}{z+d+a}\frac{z-c}{z+c}\frac{z-d-a}{z-d+a}
 =\frac{[(z-a)^2-d^2](z-c)}{[(z+a)^2-d^2](z+c)}.
\end{equation}
The first and last factors correspond to the outer rods of half-length $a$, displaced by $-d$ and $d$, respectively, whereas the middle factor corresponds to the central rod of half-length $c$. The vacuum mass parameter of the whole configuration is $2a+c$. In the presence of an electromagnetic field one cannot simply multiply the individual Reissner--Nordstr\"om potentials, since the equations for $U$ and $\Phi$ are coupled. Nevertheless, the vacuum solution motivates the choice of rational Ernst potentials with a common cubic denominator for the electrovacuum configuration we seek.

We denote the Ernst potentials on the upper regular part of the symmetry axis by $\mathcal E_{\rm ax}(z)$ and $\Phi_{\rm ax}(z)$, and analytically continue these functions to other values of $z$. We require $\mathcal E$ to be even and $\Phi$ to be odd under reflection across $z=0$, which implies the following relations between the axis potentials~\cite{Ernst:2006yg}:
\begin{equation}
 \mathcal E_{\rm ax}(z)\mathcal E_{\rm ax}(-z)=1,\qquad \Phi_{\rm ax}(z)=\mathcal E_{\rm ax}(z)\Phi_{\rm ax}(-z).
\end{equation}
Motivated by the vacuum configuration discussed above, we choose a common cubic denominator of the form $D(z)=z^3+Mz^2+Cz+D_0$, so that the first reflection condition is satisfied by taking the numerator $E(z)=-D(-z)$. The second condition requires an odd numerator for the electromagnetic potential. Asymptotic flatness and the gauge $\Phi\to0$ at infinity restrict its degree to be at most two, so that the numerator is proportional to $z$. Thus, within this cubic family, the two potentials have the form
\begin{equation}
 \mathcal E_{\rm ax}(z)=\frac{E(z)}{D(z)},\qquad
 \Phi_{\rm ax}(z)=\frac{Q_dz}{D(z)},\qquad
 E(z)=z^3-Mz^2+Cz-D_0.\label{eq:axisdata}
\end{equation}
The sign change of the terms proportional to $M$ and $D_0$ in the gravitational numerator follows from reflection symmetry. Furthermore, the expansions on the upper axis are
\begin{equation}
 \mathcal E_{\rm ax}(z)=1-\frac{2M}{z}+\mathcal O(z^{-2}),\qquad
 \Phi_{\rm ax}(z)=\frac{Q_d}{z^2}+\mathcal O(z^{-3}).
\end{equation}
Although $\mathcal E_{\rm ax}(z)$ is not itself $-g_{tt}$, the term $\Phi_{\rm ax}^2$ is of order $z^{-4}$ and does not affect its leading $1/z$ coefficient. Consequently, $M$ is the geometrised ADM mass parameter of the seed. The absence of a $1/z$ term in $\Phi_{\rm ax}$ also means that the total charge vanishes, while $Q_d$ is the leading electric dipole coefficient prior to electromagnetic duality.

We still need to determine $C$, $D_0$ and $Q_d$ in terms of the positions and lengths of the rods. In the Ernst reconstruction the rod endpoints are roots of the equation $\mathcal E_{\rm ax}(z)+\Phi_{\rm ax}(z)^2=0$~\cite{Ruiz:1995uh,Dulac:2024cso}. For example, the Ernst potentials of the Reissner--Nordstr\"om solution with mass parameter $m$ and charge parameter $q$ reduce on the upper axis to $(z-m)/(z+m)$ and $q/(z+m)$, respectively, for which the two roots are $z=\pm\sqrt{m^2-q^2}$. These roots give the two poles of its exterior horizon in Weyl coordinates. In our case, $\mathcal E_{\rm ax}+\Phi_{\rm ax}^2=(ED+Q_d^2z^2)/D^2$, and we require the numerator to have the six roots of Eq.~\eqref{eq:endpoints}, namely
\begin{equation}
 E(z)D(z)+Q_d^2z^2
 =\left[z^2-(d+a)^2\right]\left[z^2-(d-a)^2\right](z^2-c^2).\label{eq:spectral}
\end{equation}
This is a polynomial condition whose coefficients can be compared directly. In fact, the left-hand side is
\begin{equation}
 ED+Q_d^2z^2=z^6+(2C-M^2)z^4+(C^2-2MD_0+Q_d^2)z^2-D_0^2.
\end{equation}
Equating the coefficients of $z^4$, $z^2$ and the constant term gives
\begin{align}
 2C-M^2&=-2(d^2+a^2)-c^2,\quad
 C^2-2MD_0+Q_d^2=(d^2-a^2)^2+2c^2(d^2+a^2),\quad
 D_0^2=c^2(d^2-a^2)^2.
\end{align}
For $D_0$ we choose the sign that agrees with the denominator of the vacuum three-rod solution. Solving these algebraic equations yields
\begin{equation}
 D_0=-c(d^2-a^2),\qquad
 C=\frac12\left[M^2-2(d^2+a^2)-c^2\right],\qquad
 D(z)=z^3+Mz^2+Cz+D_0.
 \label{eq:axisdenominator}
\end{equation}
Fixing the orientation of the magnetic dipole after duality, we obtain
\begin{equation}
 Q_d=-\frac12\sqrt{\left[(M-c)^2-4a^2\right]
                         \left[4d^2-(M+c)^2\right]}.
 \label{eq:Qd}
\end{equation}
It is convenient to parametrise the mass by
\begin{equation}
 M=2a+c+\delta_0,\qquad 0<\delta_0<2(d-a-c).
 \label{eq:domain}
\end{equation}
Both factors under the square root in Eq.~\eqref{eq:Qd} are then positive. For $\delta_0=0$, the axis potentials reduce to those of the vacuum solution, whereas the charged configurations are described by the parameter range in Eq.~\eqref{eq:domain}. The six roots of Eq.~\eqref{eq:spectral} determine the endpoints of the three rods, whose interpretation as regular horizons will be established later.

Having determined the Ernst potentials on the symmetry axis, we reconstruct the solution by means of Sibgatullin's integral method~\cite{MankoSibgatullin1993}. In this method, the potentials $\mathcal E(\rho,z)$ and $\Phi(\rho,z)$ are expressed as integrals involving the axis potentials $\mathcal E_{\rm ax}(z)$ and $\Phi_{\rm ax}(z)$ and an auxiliary function that satisfies a linear integral equation and a normalisation condition. For rational axis potentials, the problem reduces to a finite system of linear equations~\cite{Ruiz:1995uh,Dulac:2024cso}. In our case, the auxiliary function contains a constant and six simple-pole terms associated with the roots $\alpha_k$ of Eq.~\eqref{eq:spectral}. The resulting seven coefficients are determined by the normalisation condition and six further linear equations, whose entries involve the three roots $\beta_i$ of $D(z)$ and the distances from $(\rho,z)$ to the rod endpoints,
\begin{equation}
 r_j(\rho,z)=\sqrt{\rho^2+(z-\alpha_j)^2},\quad j=1,\ldots,6.
 \label{eq:distances}
\end{equation}
Solving this system by Cramer's rule gives the Ernst potentials as ratios of determinants, $\mathcal E=E_+/E_-$ and $\Phi=\mathfrak F/E_-$. Rather than calculating the auxiliary roots $\beta_i$ explicitly, we eliminate them by the algebraic reduction described in Appendix~\ref{app:reconstruction}. This leaves expressions depending only on the parameters of the solution and the distances $r_j$, which will also be useful in studying the regularity of the geometry.

To express the resulting determinants explicitly, we introduce
\begin{equation}
 w_k=\alpha_kD(\alpha_k),\quad
 v_k=Q_d\alpha_k^2,
\end{equation}
and the six-component row vectors $A_j$ and $C_j$, with $j=0,1,2$, given by
\begin{equation}
 \begin{aligned}
 (A_0)_k&=\alpha_k(C+M\alpha_k+\alpha_k^2),\quad
 (A_1)_k=\alpha_k(M+\alpha_k),\quad
 (A_2)_k=\alpha_k,\\
 (C_0)_k&=-2D_0(D_0+M\alpha_k^2),\quad
 (C_1)_k=-2\alpha_k(C\alpha_k^2-D_0M-M^2\alpha_k^2+\alpha_k^4),\quad
 (C_2)_k=-2\alpha_k^2(C+\alpha_k^2).
 \end{aligned}
 \label{eq:detrows}
\end{equation}
Defining $w=(w_1,\ldots,w_6)$, $v=(v_1,\ldots,v_6)$ and $(rA_j)_k=r_k(A_j)_k$, the matrices associated with the Ernst potentials, together with the additional matrix $L_I$ required to obtain the magnetic potential, take the form
\begin{equation}
 L_\pm=\begin{pmatrix}
 1&w\\
 \pm1&rA_0\\
 0&rA_1\\
 0&rA_2\\
 0&C_0\\
 0&C_1\\
 0&C_2
 \end{pmatrix},\quad
 L_F=\begin{pmatrix}
 0&v\\
 -1&rA_0\\
 0&rA_1\\
 0&rA_2\\
 0&C_0\\
 0&C_1\\
 0&C_2
 \end{pmatrix},\quad
 L_I=\begin{pmatrix}
 0&0&v\\
 z&1&w\\
 0&-1&rA_0\\
 -1&0&rA_1\\
 0&0&rA_2\\
 -2D_0&0&C_0\\
 0&0&C_1\\
 -2M&0&C_2
 \end{pmatrix}.
 \label{eq:detmatrices}
\end{equation}
Accordingly, the functions defining the solution are
\begin{equation}
 E_\pm=-\frac{\det L_\pm}{\prod_{k=1}^6w_k},\quad
 \mathfrak F=-\frac{\det L_F}{\prod_{k=1}^6w_k},\quad
 \mathfrak I=-\frac{\det L_I}{\prod_{k=1}^6w_k},
 \label{eq:detfields}
\end{equation}
and the normalisation constant is given by
\begin{equation}
 K=-\frac{1}{\prod_{k=1}^6w_k}\det\begin{pmatrix}
 A_0\\A_1\\A_2\\C_0\\C_1\\C_2
 \end{pmatrix}
 =\frac{2^{16}a^2d^2[(d+a)^2-c^2]^2[(d-a)^2-c^2]^2}
 {c(d^2-a^2)[(M-c)^2-4a^2]^3[4d^2-(M+c)^2]^3}>0.
 \label{eq:detK}
\end{equation}
The derivation of the magnetic determinant is also given in Appendix~\ref{app:reconstruction}.

The electrostatic solution reconstructed in this way has $e^{2U}=\mathcal E+\Phi^2$ and hence $e^{2U}=(E_+E_-+\mathfrak F^2)/E_-^2$. The remaining metric coefficient follows from the first-order equations for $k$ or, equivalently, from the determinant normalisation. In order to obtain a purely magnetic solution we use electromagnetic duality. With the orientation chosen in Eq.~\eqref{eq:Qd}, the electric and magnetic potentials are related by
\begin{equation}
 \partial_\rho\psi=\rho e^{-2U}\partial_z\Phi,\qquad
 \partial_z\psi=-\rho e^{-2U}\partial_\rho\Phi.
\end{equation}
The integrability of these relations is the electrostatic Maxwell equation. The determinant $\mathfrak I$ in Eq.~\eqref{eq:detfields} provides their integrated form with $\psi=0$ on the outer axis. Thus, the metric functions and the magnetic potential of the asymptotically flat seed are
\begin{equation}
 \begin{aligned}
  n^2(\rho,z)&=\frac{\mathscr B}{E_-^2},\qquad
  h^2(\rho,z)=\frac{E_-^2}{K^2\prod_{j=1}^{6}r_j},\quad
  \psi(\rho,z)=-\frac{\mathfrak I}{E_-}\,,
 \end{aligned}
 \label{eq:seedfunctionsoverview}
\end{equation}
where we have defined
\begin{equation}
    \mathscr B=E_+E_-+\mathfrak F^2\,.
\end{equation}
The functions $\mathfrak F$, $\mathfrak I$ and $\mathscr B$ depend on $(\rho,z)$, whereas $K$ is constant. Taking the positive roots of $n^2$ and $h^2$ in the exterior, the line element and the electromagnetic potential of the seed solution read
\begin{equation}
 \dd s_0^2=-n^2\dd t^2+h^2(\dd\rho^2+\dd z^2)
 +\frac{\rho^2}{n^2}\dd\phi^2,\quad
 A_\mu^{(0)}=(0,0,0,\psi).
 \label{eq:seedmetric}
\end{equation}

The asymptotic behaviour of the seed, with $\rho=R\sin\theta$
and $z=R\cos\theta$, is
\begin{equation}
 n=1-\frac{M}{R}+\mathcal{O}(R^{-2}),\qquad
 \psi=-\frac{Q_d\sin^2\theta}{R}+\mathcal{O}(R^{-2}).\label{eq:seedasymptotic}
\end{equation}
The asymptotic mass can now also be read directly from the metric: the spatial metric in asymptotically Cartesian coordinates is $(1+2M/R)\delta_{ij}+\mathcal O(R^{-2})$, and the ADM mass is $M/G$. It is the mass of the whole seed configuration and not a sum of three independently defined ADM masses. As for the electromagnetic field, Eq.~\eqref{eq:seedasymptotic} gives $F_{\theta\phi}=-2Q_d\sin\theta\cos\theta/R+\mathcal O(R^{-2})$. The radial magnetic field measured by a static observer is given by
\begin{equation}
 B^{\hat R}=\frac{F_{\theta\phi}}{\sqrt{g_{\theta\theta}g_{\phi\phi}}}
 =\frac{n}{hR^2\sin\theta}F_{\theta\phi}
 =-\frac{2Q_d\cos\theta}{R^3}+\mathcal O(R^{-4}),
\end{equation}
where we have used the asymptotic behaviour $n/h=1+\mathcal O(R^{-1})$. Thus, the seed has vanishing total magnetic charge and a magnetic dipole moment $-Q_d$.

So far, we have obtained an asymptotically flat magnetostatic
solution with two struts between the black holes. In order to
remove these struts, we shall introduce an external magnetic
field by means of a Harrison
transformation~\cite{Harrison:1968wue,Ernst:1976mzr,Barrientos:2024pkt}.

Let us briefly explain how the Harrison transformation
works in our magnetostatic configuration. The main idea
is to reduce the theory along the axial Killing vector
$\partial_\phi$ and find a symmetry of the resulting
three-dimensional action that allows us to introduce
an external magnetic field. To do so, we define the
squared norm of the axial Killing vector as
$X=g_{\phi\phi}^{(0)}=\rho^2/n^2$ and rewrite the seed
line element as
$\dd s_0^2=X\dd\phi^2+X^{-1}\gamma_{ab}\dd x^a\dd x^b$,
with $x^a=(t,\rho,z)$. Since all the fields are independent
of $\phi$, with $g_{a\phi}=0$, $A_\phi=\psi$ and $A_a=0$,
the action~\eqref{eq:action} reduces, up to a boundary term, to
\begin{equation}
 S_3=\frac{1}{8G}\int\dd^3x\sqrt{-\gamma}\left[R[\gamma]-\frac{\gamma^{ab}\partial_aX\partial_bX}{2X^2}-\frac{2\gamma^{ab}\partial_a\psi\partial_b\psi}{X}\right].
 \label{eq:axialreduction}
\end{equation}
The factor $1/(8G)$ corresponds to the azimuthal period $2\pi$. The last two terms describe scalar fields with the metric $2[(\dd\psi)^2+(\dd\sqrt X)^2]/X$ on their space of values. Introducing $Z=\psi+i\sqrt X$, this is the metric $2\dd Z\dd\bar Z/(\operatorname{Im}Z)^2$ of the upper half-plane, which is invariant under real fractional linear transformations. In particular, consider the map
\begin{equation}
 Z\longrightarrow Z_B=\frac{Z}{1+BZ/2},\qquad B\in\mathbb R.
 \label{eq:axialmobius}
\end{equation}
This map leaves the metric invariant, since $\dd Z_B=\dd Z/(1+BZ/2)^2$ and $\operatorname{Im}Z_B=\operatorname{Im}Z/|1+BZ/2|^2$. Thus, keeping $\gamma_{ab}$ fixed, we obtain another solution of the reduced equations and hence of the four-dimensional Einstein--Maxwell equations wherever the transformation is regular.

Equivalently, the axial Ernst potentials of the magnetostatic seed are $\mathcal E_a=-X-\psi^2$ and $\Phi_a=\psi$. Equation~\eqref{eq:axialmobius} gives the real sector of the Harrison transformation,
\begin{align}
 \mathcal E_B&=\frac{\mathcal E_a}{\Lambda},\quad
 \Phi_B=\frac{\Phi_a-B\mathcal E_a/2}{\Lambda},\quad
 \Lambda=1+B\Phi_a-\frac{B^2}{4}\mathcal E_a.
 \label{eq:staticHarrison}
\end{align}
In these expressions $\Lambda=|1+BZ/2|^2=(1+B\psi/2)^2+B^2X/4$. The transformed axial norm is $-\mathcal E_B-\Phi_B^2=X/\Lambda^2$, whereas $\Phi_B$ gives the new magnetic potential. Since $\gamma_{ab}$ is unchanged, the other metric components acquire a factor $\Lambda^2$. Using the functions of the seed in Eq.~\eqref{eq:seedfunctionsoverview}, we find
\begin{equation}
 \Lambda(\rho,z)=\left(1-\frac{B\mathfrak I}{2E_-}\right)^2
           +\frac{B^2\rho^2E_-^2}{4\mathscr B}.
 \label{eq:Lambda}
\end{equation}
The resulting exact solution of the Einstein--Maxwell equations is then given by
\begin{equation}
 \dd s^2=-\frac{\Lambda^2\mathscr B}{E_-^2}\dd t^2
 +\frac{\Lambda^2E_-^2}{K^2\prod_{j=1}^{6}r_j}
    (\dd\rho^2+\dd z^2)
 +\frac{\rho^2E_-^2}{\Lambda^2\mathscr B}\dd\phi^2.
 \label{eq:metric}
\end{equation}
Its electromagnetic potential is $A=A_\phi(\rho,z)\,\dd\phi$, where
\begin{equation}
 A_\phi(\rho,z)=
 \frac{1}{\Lambda}\Big[\dfrac B2\left(
  \dfrac{\mathfrak I^2}{E_-^2}
  +\dfrac{\rho^2E_-^2}{\mathscr B}\right)-\frac{\mathfrak I}{E_-}\Big].
 \label{eq:Atransform}
\end{equation}
For $B=0$ we recover the seed. To understand the physical meaning of $B$, let us apply the same transformation to Minkowski space, for which $n=h=1$ and $\psi=0$. In this case we obtain the Melvin universe~\cite{Melvin:1963qx,Ernst:1976mzr},
\begin{align}
 \dd s^2&=\Lambda_{\rm M}^2(-\dd t^2+\dd\rho^2+\dd z^2)+\frac{\rho^2}{\Lambda_{\rm M}^2}\dd\phi^2,\qquad
 A_\phi=\frac{B\rho^2}{2\Lambda_{\rm M}},\qquad \Lambda_{\rm M}=1+\frac{B^2\rho^2}{4}.
 \label{eq:Melvinlimit}
\end{align}
The magnetic field along the $z$ direction measured by a static observer is given by
\begin{equation}
 F_{\hat\rho\hat\phi}
 =\frac{F_{\rho\phi}}{\sqrt{g_{\rho\rho}g_{\phi\phi}}}
 =\frac{1}{\rho}\partial_\rho A_\phi
 =\frac{B}{\Lambda_{\rm M}^2}.
\end{equation}
Thus, $B$ represents the magnetic field on the symmetry axis of the Melvin universe, with its sign determining the orientation of the field, and has dimensions of inverse length. From Eq.~\eqref{eq:seedasymptotic}, the magnetised three-black-hole solution approaches the Melvin universe at large $|z|$ for fixed $\rho$ and is therefore no longer asymptotically flat for $B\ne0$. This change in the asymptotic geometry depends on the Killing vector associated with the Harrison transformation. For example, applying a Harrison transformation with respect to the timelike Killing vector of Schwarzschild yields the asymptotically flat Reissner--Nordstr\"om solution~\cite{Astorino:2021boj}. The mass parameter $M$ characterises the whole configuration, while the masses associated with the individual horizons will be determined in Sec.~\ref{sec:horizonmasses}.

To simplify the analysis of the magnetised solution, in what follows we use $N=\Lambda n$ and $H=\Lambda h$, so that $-g_{tt}=N^2$ and $g_{\rho\rho}=g_{zz}=H^2$.

\subsection{Magnetic balance and horizon charges}

Let us now determine the value of the external magnetic field for which the conical singularities between the black holes disappear. Consider a small circle around the symmetry axis away from the horizons, with constant values of $t$ and $z$. Its proper radius is given by $\int_0^\rho H(\tilde\rho,z)\dd\tilde\rho=H(0,z)\rho+\mathcal{O}(\rho^3)$, whereas its circumference is $2\pi\rho/N$. In order for the symmetry axis to be regular, the ratio between these two quantities (circumference over radius) must approach $2\pi$ as $\rho\to0$. For the seed solution, the metric function $k$ introduced in Eq.~\eqref{eq:weylansatz} is related to $n$ and $h$ through
\begin{equation}
 e^{2k}=n^2h^2.
\end{equation}
Using $N=\Lambda n$ and $H=\Lambda h$, we find that the above ratio is given by $2\pi/(\Lambda^2e^k)$ on the axis. Thus, the corresponding angular deficit is $2\pi[1-(\Lambda^2e^k)^{-1}]$, where a negative value corresponds to a strut and a positive one to a string. Therefore, for an azimuthal coordinate with period $2\pi$, the regularity condition on the symmetry axis reads
\begin{equation}
 \left.\Lambda^4e^{2k}\right|_{\rm axis}=1.
 \label{eq:flatness}
\end{equation}
Since $X$ vanishes on the axis away from the horizons, the Harrison factor reduces to $\Lambda|_{\rm axis}=(1+B\psi/2)^2$, where $\psi$ is constant on each segment of the axis. On the two outer segments, we have $\psi=0$ and $e^{2k}=1$, so that the regularity condition~\eqref{eq:flatness} is satisfied for any value of $B$. On the other hand, due to reflection symmetry, the two inner segments have the same values of $\psi$ and $k$, which we denote by $\psi_g$ and $k_g$, respectively. Substituting $r_k=|z-\alpha_k|$ into the expressions for the seed solution, we obtain (see Appendix~\ref{app:reconstruction})
\begin{align}
 \psi_g&=-\frac{2Q_d}{2d-M-c},\quad
 e^{2k_g}=
 \frac{(d^2-a^2)^2\left[(M+c)^2-4d^2\right]^4}
 {256d^4\left[(d+a)^2-c^2\right]^2
 \left[(d-a)^2-c^2\right]^2}.
 \label{eq:gapseed}
\end{align}
For the parameter range considered in Eq.~\eqref{eq:domain}, we have $\psi_g>0$ and $0<e^{2k_g}<1$, meaning that the seed solution contains two struts. In general, one would need to impose two different conditions to remove these struts. However, due to reflection symmetry, both conditions reduce to
\begin{equation}
 \left(1+\frac{B\psi_g}{2}\right)^8e^{2k_g}=1.
 \label{eq:balance_explicit}
\end{equation}
Solving the above equation for $B$ and choosing the branch $1+B\psi_g/2>0$, we find
\begin{equation}
 \lambda_g=(e^{2k_g})^{-1/8},\quad
 B_{\rm bal}=\frac{2(\lambda_g-1)}{\psi_g}>0.
 \label{eq:Bbalance}
\end{equation}
For this value of the external magnetic field, the Harrison factor on the two inner segments is given by $\Lambda_g=\lambda_g^2$. Thus, as in the case of a nonextremal magnetic dihole~\cite{Manko:2008gb}, both struts can be removed by introducing a single external magnetic field. Notice that there is no need to change the period of the azimuthal coordinate after the Harrison transformation.

Having determined the external magnetic field required for mechanical equilibrium, let us now calculate the magnetic charges of the three black holes. The magnetic charge of each black hole is given by $P_i=(4\pi)^{-1}\int_{\mathcal H_i}F$, where the integral is taken with the outward orientation. For our solution, the integral reduces to half the difference between the values of $A_\phi$ at the southern and northern poles of each horizon. Using Eq.~\eqref{eq:Atransform} with $B=B_{\rm bal}$, we find
\begin{equation}
 P_L=-P,\quad P_c=0,\quad P_R=P,\quad
 P=\frac{\psi_g}{2\lambda_g}.
 \label{eq:charges}
\end{equation}
In fact, the magnetic potential vanishes on the two outer segments of the axis, whereas on the two inner segments it takes the value $A_g=\psi_g/\lambda_g=2P$. Hence, as desired, the two outer black holes have opposite magnetic charges, while the central one is magnetically neutral. The total magnetic charge of the configuration also vanishes. Notice that for each of the two charged black holes, different gauge choices are needed to make the electromagnetic potential regular at the two poles of the horizon. These gauge transformations leave the Maxwell tensor unchanged.

\subsection{Isothermal configurations and regularity}\label{sec:thermal}

Although we have removed the struts between the black holes, this does not necessarily imply that they are in thermal equilibrium. Due to reflection symmetry, the two outer black holes have the same temperature, which in general differs from that of the central one. Let us now determine the conditions under which the three black holes have the same nonzero temperature.

For the static metric~\eqref{eq:metric}, the surface gravity of each black hole is given by
\begin{equation}
 \kappa_i=\left.\lim_{\rho\to 0^+}
 \frac{\partial_\rho N}{H}\right|_{z=z_i},
 \quad (z_L,z_C,z_R)=(-d,0,d),
 \label{eq:kappadefinition}
\end{equation}
where $N=\Lambda n$ and $H=\Lambda h$. Since $n$ vanishes at the horizons and $\Lambda$ is regular there, we find that $\kappa_i=\lim_{\rho\to 0^+}(\partial_\rho n)/h$. Hence, the surface gravities are unchanged by the Harrison transformation. To calculate them, we expand the function $\mathscr B$ in powers of $\rho^2$ around each rod. Since $\mathscr B$ vanishes at $\rho=0$ on the rods, we only need its leading nonvanishing term, together with the values of $E_-$ and $h$ there. Furthermore, since the surface gravity is constant along each regular horizon, we can evaluate the above expressions at the centres of the rods. We then obtain
\begin{align}
 \kappa_o&=\frac{16ad\left[(d+a)^2-c^2\right]}
 {(d+a)(M-c+2a)^2(M+c+2d)^2},\label{eq:kappao}\\
 \kappa_c&=\frac{4d^2(c+d-a)^2(c+d+a)^2}
 {(d^2-a^2)c(M+c+2d)^4}.\label{eq:kappac}
\end{align}
Here, $\kappa_o$ denotes the surface gravity of either of the two outer black holes, while $\kappa_c$ denotes that of the central one. Notice that both expressions are positive in the parameter range~\eqref{eq:domain}. In order for the three black holes to be in thermal equilibrium, we require $\kappa_o=\kappa_c$. Using $M=2a+c+\delta_0$, this condition becomes
\begin{equation}
 4a(d-a)c(d+a-c)\left[2(a+c+d)+\delta_0\right]^2
 =d(c+d-a)^2(c+d+a)(4a+\delta_0)^2.
 \label{eq:thermal}
\end{equation}
For given values of $(a,d,\delta_0)$, the above equation is quartic in $c$ and can admit more than one root compatible with Eq.~\eqref{eq:domain}. Thus, for a given outer rod length and separation between the black holes, we can choose $c$ and $\delta_0$ such that the three black holes have the same temperature. As we shall see in the next section, the remaining freedom in these parameters allows us to impose an additional condition on the magnetic flux through the central horizon.

So far, we have determined the conditions for the three black holes to be in mechanical and thermal equilibrium. We still need to show that the corresponding solutions are regular outside and at the horizons. From Eq.~\eqref{eq:seedfunctionsoverview}, we need to establish that $E_->0$ and $\mathscr B>0$ outside the rods. Since the determinant expressions are polynomials in the distances $r_k$, we can study the signs of these functions directly. In particular, it is convenient to study the sign of $\mathscr B$ on the symmetry axis and its variation with respect to $\rho^2$. In Appendix~\ref{app:regularity}, we establish these inequalities throughout the exterior for the configurations listed in Table~\ref{tab:regularitybounds}. The proof uses the determinant expressions and interval bounds over the entire exterior, rather than evaluations at isolated points.

Let us now study the geometry close to each horizon. To do so, we introduce prolate coordinates adapted to each rod,
\begin{equation}
 \rho=\sigma_i\sqrt{(x^2-1)(1-y^2)},\quad
 z=z_i+\sigma_i xy,\quad x\geq1,\quad -1\leq y\leq1,
 \label{eq:prolate}
\end{equation}
where $z_i$ and $\sigma_i$ are the centre and half-length of the corresponding rod, respectively. In these coordinates, each horizon is located at $x=1$, with its two poles at $y=\pm1$. Since $\mathscr B$ vanishes at $x=1$, we can write it as $\mathscr B=(x-1)b_i(x,y)$, where, as shown in Appendix~\ref{app:regularity}, $b_i$ is analytic and positive on the entire rod. Introducing the coordinate $u=x-1$, the part of the line element containing $\dd t$ and $\dd u$ takes the form
\begin{equation}
 \dd s^2_{t,u}=-u\,\mathcal A(u,y)\dd t^2
 +\frac{\mathcal R(u,y)}{u}\dd u^2,\quad
 \kappa_i^2=\frac{\mathcal A(0,y)}{4\mathcal R(0,y)}>0,
 \label{eq:normalmetric}
\end{equation}
where $\mathcal A$ and $\mathcal R$ are positive and analytic functions. The Einstein--Maxwell equations imply that the ratio $\mathcal A(0,y)/\mathcal R(0,y)$ is independent of $y$, and hence the surface gravity is constant on each horizon. In order to remove the coordinate singularity at $u=0$, we introduce the ingoing coordinate
\begin{equation}
 v=t+\frac{\log u}{2\kappa_i}.
\end{equation}
The above line element then becomes
\begin{equation}
 \dd s^2_{v,u}=-u\mathcal A\,\dd v^2
 +\frac{\mathcal A}{\kappa_i}\dd v\,\dd u
 +\frac{\mathcal R-\mathcal A/(4\kappa_i^2)}{u}\dd u^2.
\end{equation}
From Eq.~\eqref{eq:normalmetric}, we have $\mathcal A(0,y)=4\kappa_i^2\mathcal R(0,y)$, so that the numerator of the last term vanishes at $u=0$. Since both functions are analytic, the last term is regular there. Thus, the metric can be smoothly extended across the open part of each horizon.

The above coordinates, however, are not sufficient to study the regularity of the metric at the poles of the horizons, where the axial Killing vector vanishes. In Appendix~\ref{app:regularity}, we introduce coordinates adapted to these points and show that both the metric and the Maxwell tensor are regular there when the adjacent segments of the symmetry axis are regular. Moreover, the inequalities used to establish regularity remain satisfied for sufficiently small variations of the parameters.

Having studied the regularity of the horizons, let us calculate their areas and temperatures. The area element of each horizon is given by
\begin{equation}
 \dd\mathcal A_i
 =\lim_{\rho\to0}\sqrt{g_{zz}g_{\phi\phi}}\,
 \dd z\,\dd\phi
 =\frac{\sigma_i}{\kappa_i}\dd y\,\dd\phi.
 \label{eq:areadensity}
\end{equation}
Integrating over $-1\leq y\leq1$ and using the period $2\pi$ for the azimuthal coordinate, we obtain
\begin{equation}
 \mathcal A_i=\frac{4\pi\sigma_i}{\kappa_i},\quad
 T_i=\frac{\kappa_i}{2\pi}.
 \label{eq:areas}
\end{equation}
Both the horizon areas and the temperatures are unchanged by the Harrison transformation in our construction. As we have already shown, the surface gravities do not depend on $B$. Similarly, the factors of $\Lambda$ in $g_{zz}$ and $g_{\phi\phi}$ cancel in the area element~\eqref{eq:areadensity}. In general, however, one may need to change the period of the azimuthal coordinate after the Harrison transformation, as happens for the magnetised Kerr--Newman solution~\cite{Gibbons:2013dna}. If the new period is $\Delta\phi$, the area acquires a factor $\Delta\phi/(2\pi)$. Likewise, a different normalisation of the timelike Killing vector changes the surface gravity. In our case, neither of these rescalings is needed, since the period of $\phi$ remains $2\pi$ and $N\to1$ as $|z|\to\infty$ on the symmetry axis. Hence, we can first impose thermal equilibrium on the seed solution and subsequently remove the struts without changing the temperatures or areas of the black holes, although their horizon geometries are modified.

Finally, let us briefly discuss the causal structure of the exterior. For this purpose, we introduce the optical metric by dividing the spatial part of the line element by $N^2$. Using Eq.~\eqref{eq:metric}, we find
\begin{equation}
 \dd\ell_{\rm opt}^2=
 \frac{h^2}{n^2}(\dd\rho^2+\dd z^2)
 +\frac{\rho^2}{\Lambda^4n^4}\dd\phi^2.
 \label{eq:optical}
\end{equation}
Notice that the Harrison factor cancels in the part of the metric associated with the coordinates $\rho$ and $z$. Since $h/n\to1$ at infinity, the optical distance to infinity diverges. Similarly, close to each horizon, Eq.~\eqref{eq:normalmetric} gives $\dd\ell_{\rm opt}\sim|\dd u|/(2\kappa_i u)$ in the normal direction, so that the optical distance to the horizon also diverges. The same conclusion holds at the poles using the regular coordinates introduced in Appendix~\ref{app:regularity}. Since there are no other boundaries or singularities in the exterior, the optical metric is complete. Consequently, the hypersurfaces of constant $t$ are Cauchy surfaces for the static exterior~\cite{Sanchez:2004mg}.

The regular isothermal configurations constructed here allow us to investigate how the two magnetically charged black holes affect the field on the central horizon.

\section{Magnetic screening of the neutral horizon}\label{sec:screening}
Having determined the conditions for mechanical and thermal
equilibrium, we will now investigate whether the magnetic field
produced by the two charged black holes can compensate the
external magnetic field on the central horizon. In particular,
we would like to know whether the magnetic flux through each
hemisphere can vanish and how much the magnetic field and the
geometry of the horizon differ from those of a single black
hole immersed in an external magnetic field.

\subsection{Horizon geometry and magnetic field}

In order to study the magnetic field on the central horizon, let us first determine the magnetic potential and the geometry of this horizon. On the central rod ($-c\leq z\leq c$), we have $r_j=|z-\alpha_j|$, so that the determinants reduce to polynomials in $z$. To obtain the squared norm of the axial Killing vector on the horizon, we also need to expand $n^2$ around $\rho=0$, since both $\rho^2$ and $n^2$ vanish there. Using Eq.~\eqref{eq:Qd}, we obtain the following expressions for the magnetic potential and the axial norm of the seed solution on the central horizon:
\begin{align}
 \psi_H(z)&=-\frac{2Q_d(2cd+d^2-a^2+z^2)}{\mathcal D_H(z)},\label{eq:psiH}\\
 q_H(z)&\equiv\left.\frac{\rho^2}{n^2}\right|_H
 =\frac{4(M+c+2d)^2(c^2-z^2)\left[(d+a)^2-z^2\right]\left[(d-a)^2-z^2\right]}
 {\mathcal D_H(z)^2},\label{eq:qH}
\end{align}
where we have defined
\begin{equation}
 \mathcal D_H(z)=(M+c+2d)(c^2-z^2)+\left[(d+c)^2-a^2\right](2d-M-c).
\end{equation}
Notice that the minimum of $\mathcal D_H(z)$ on the horizon is reached at its two poles, where
\begin{equation}
 \mathcal D_H(\pm c)=\left[(d+c)^2-a^2\right](2d-M-c)>0.
 \label{eq:denpositive}
\end{equation}
Hence, both $\psi_H(z)$ and $q_H(z)$ are well defined on the entire horizon. From the Harrison transformation, the corresponding expressions for $\Lambda$ and the magnetic potential on the magnetised horizon are given by
\begin{equation}
 \Lambda_H=\left(1+\frac{B\psi_H}{2}\right)^2+\frac{B^2q_H}{4},\quad
 A_\phi^H=\frac{\psi_H+\frac B2(\psi_H^2+q_H)}{\Lambda_H}.
 \label{eq:AH}
\end{equation}
At the poles of the central horizon, we have $q_H(\pm c)=0$ and $\psi_H(\pm c)=\psi_g$. Thus, the magnetic potential takes the same value at both poles, namely $A_\phi^H(-c)=A_\phi^H(c)=A_g$, in agreement with the fact that the central black hole has no magnetic charge. However, the magnetic potential is not necessarily constant along the horizon.

It is convenient to parametrise the central horizon by the coordinate $y=z/c$, with $-1\leq y\leq1$. Introducing the area radius $R_A^2=\mathcal A_c/(4\pi)=c/\kappa_c$, the induced metric on the horizon can be written as
\begin{equation}
 \dd\sigma^2=
 \frac{R_A^4\Lambda_H(cy)^2}{q_H(cy)}\dd y^2
 +\frac{q_H(cy)}{\Lambda_H(cy)^2}\dd\phi^2.
 \label{eq:intrinsic}
\end{equation}
The corresponding area element is $\dd\mathcal A_c=R_A^2\dd y\,\dd\phi$. Thus, the coordinate $y$ allows us to compare the magnetic field at points enclosing the same fraction of the horizon area in different solutions, even when their horizons have different shapes. For a spherical horizon, this coordinate reduces to $y=\cos\theta$.

Using the magnetic potential in Eq.~\eqref{eq:AH}, the Maxwell tensor on the central horizon satisfies $F_{y\phi}=\partial_y A_\phi^H(cy)$. Hence, the normal component of the magnetic field and the corresponding magnetic fluxes through the northern hemisphere are given by
\begin{align}
 b_H(y)&=\frac{1}{R_A^2}
 \frac{\dd}{\dd y}A_\phi^H(cy),\label{eq:bH}\\
 \Phi_N&=2\pi\left[A_\phi^H(c)-A_\phi^H(0)\right],
 \label{eq:signed}\\
 \Phi_N^{\rm abs}&=2\pi\int_0^1
 \left|\frac{\dd}{\dd y}A_\phi^H(cy)\right|
 \dd y.\label{eq:unsigned}
\end{align}
Here $\Phi_N$ is the net magnetic flux through the northern hemisphere. Notice that this quantity can vanish even if the magnetic field is nonzero on the horizon, provided that the contributions from different regions of the hemisphere cancel. For this reason, we also consider $\Phi_N^{\rm abs}$, which accounts for the magnetic flux irrespective of its direction. In particular, the average magnitude of the normal magnetic field on the hemisphere is given by $\Phi_N^{\rm abs}/(2\pi R_A^2)$.

Due to reflection symmetry, the magnetic potential satisfies $A_\phi^H(-cy)=A_\phi^H(cy)$, and hence $b_H(-y)=-b_H(y)$. Consequently, the net magnetic fluxes through the northern and southern hemispheres have opposite signs, although they need not vanish individually. For the magnetic fluxes, we use the orientation $\dd y\wedge\dd\phi$, which is opposite to that used to define the magnetic charges in Eq.~\eqref{eq:charges}. Both the magnetic field and the fluxes are independent of an additive constant in the magnetic potential.

\subsection{Magnetic compensation and local screening}

Let us first investigate whether it is possible to have configurations in which the net magnetic flux through each hemisphere of the central horizon vanishes. From Eq.~\eqref{eq:signed}, this requires the magnetic potential to take the same value at the equator and the poles of the horizon, i.e. $A_\phi^H(0)=A_\phi^H(c)$. Recall that at both poles we have $q_H(\pm c)=0$ and $\psi_H(\pm c)=\psi_g$, so that Eq.~\eqref{eq:AH} reduces to $A_\phi^H(\pm c)=\psi_g/(1+B\psi_g/2)$. Equating this expression to the magnetic potential evaluated at $z=0$, the terms quadratic in $B$ cancel and we can solve the resulting equation for the external magnetic field. Using Eqs.~\eqref{eq:psiH} and \eqref{eq:qH}, we find
\begin{equation}
 \begin{aligned}
 B=B_{\rm comp}
 &=-\frac{2[\psi_H(0)-\psi_g]}
 {q_H(0)+\psi_H(0)[\psi_H(0)-\psi_g]}
 =-\frac{4Q_dd}
 {\left[4d^2-(M+c)^2\right]
 \left[d^2+(M-c)d+a^2\right]}.
 \end{aligned}
 \label{eq:Bcomp}
\end{equation}
Notice that, in general, the value of the magnetic field required to cancel the magnetic flux through each hemisphere differs from the one required to remove the struts between the black holes. However, both $B_{\rm comp}$ and $B_{\rm bal}$ depend on the parameters of the seed solution, and hence we can look for configurations for which these two values coincide. If we also require the three black holes to be in thermal equilibrium, we need to solve the following two equations:
\begin{equation}
 \kappa_o=\kappa_c,\quad B_{\rm comp}=B_{\rm bal}.
 \label{eq:compensatedsystem}
\end{equation}
Recall that our seed solution contains four independent parameters $(a,c,d,\delta_0)$, with $M=2a+c+\delta_0$. Since the external magnetic field is already determined by the mechanical equilibrium condition, $B=B_{\rm bal}$, we can prescribe the length of the outer rods and the separation between the black holes through $a$ and $d$ and solve Eq.~\eqref{eq:compensatedsystem} numerically for $c$ and $\delta_0$. For example, choosing $d/a=40$, we find a solution with $c/a\simeq2.816512$ and $\delta_0/a\simeq2.682212$. The existence and regularity of this solution are established in Appendix~\ref{app:regularity}. Moreover, since the Jacobian of the two equations with respect to $c$ and $\delta_0$ is nonsingular at this solution, the implicit-function theorem ensures that we can vary the separation $d/a$ in a neighbourhood of this configuration and obtain other solutions satisfying the same conditions.

Although the net magnetic flux through each hemisphere vanishes for these solutions, this does not imply that the magnetic field vanishes everywhere on the central horizon. In fact, as we shall show below, the vanishing flux results from a change in the direction of the magnetic field within each hemisphere. To understand this behaviour, let us first examine the magnetic potential on the horizon. Substituting $B=B_{\rm comp}=B_{\rm bal}$ into Eq.~\eqref{eq:AH} and subtracting the value of the potential at the poles, we obtain
\begin{equation}
 A_\phi^H(z)-A_g=-\frac{2B(M+c+2d)z^2(c^2-z^2)}
 {\lambda_g\mathcal D_H(z)\Lambda_H(z)}.
 \label{eq:compensatedprofile}
\end{equation}
Since all the factors in the denominator are positive, we have $A_\phi^H(z)<A_g$ for $0<|z|<c$, whereas $A_\phi^H(0)=A_\phi^H(\pm c)=A_g$. Thus, the magnetic potential must have at least one minimum within each hemisphere. Recalling that the normal component of the magnetic field is proportional to the derivative of this potential, it follows that the magnetic field changes sign between the equator and each pole.

More specifically, using Eq.~\eqref{eq:bH} together with Eq.~\eqref{eq:compensatedprofile}, we find that the magnetic field on the central horizon is given by
\begin{equation}
 b_H(y)=-\frac{4Bc^3\kappa_c(M+c+2d)y}{\lambda_g}
 \frac{\mathcal D_H(0)\Lambda_H(0)(1-y^2)^2
 -\mathcal D_H(c)\lambda_g^2y^4}
 {[\mathcal D_H(cy)\Lambda_H(cy)]^2}.
 \label{eq:pointwisefield}
\end{equation}
As expected from reflection symmetry, the magnetic field vanishes at the equator ($y=0$). Since $\mathcal D_H(0)\Lambda_H(0)>0$ and $\mathcal D_H(c)\lambda_g^2>0$, the normal magnetic field also vanishes along precisely one circle in each hemisphere, located at $y=\pm y_{\rm rev}$, where
\begin{equation}
 y_{\rm rev}=\left[1+\sqrt{
 \frac{\mathcal D_H(c)\lambda_g^2}
 {\mathcal D_H(0)\Lambda_H(0)}}\right]^{-1/2}.
 \label{eq:reversal}
\end{equation}
In particular, in the northern hemisphere the magnetic field is negative for $0<y<y_{\rm rev}$ and positive for $y_{\rm rev}<y\leq1$. At the poles, Eq.~\eqref{eq:pointwisefield} reduces to
\begin{equation}
 b_H(1)=-b_H(-1)=
 \frac{4Bc^3\kappa_c(M+c+2d)}
 {\lambda_g^3\mathcal D_H(c)}>0.
 \label{eq:polarfield}
\end{equation}
Hence, the magnetic field does not vanish at the poles, even though the net magnetic flux through each hemisphere is zero.

In order to determine how much the magnetic field is suppressed on the horizon, we need to consider its magnitude rather than the net magnetic flux. Since we have found that the field changes sign only once within each hemisphere, the integral in Eq.~\eqref{eq:unsigned} can be calculated by separating the northern hemisphere into the two intervals $0\leq y\leq y_{\rm rev}$ and $y_{\rm rev}\leq y\leq1$. Taking into account that the magnetic potential decreases in the first interval and increases in the second one, and that it has the same value at $y=0$ and $y=1$, we obtain
\begin{equation}
 \begin{aligned}
 \Phi_N^{\rm abs}
 &=4\pi[A_g-A_\phi^H(cy_{\rm rev})]
 =\frac{8\pi B(M+c+2d)c^4y_{\rm rev}^2(1-y_{\rm rev}^2)}
 {\lambda_g\mathcal D_H(cy_{\rm rev})\Lambda_H(cy_{\rm rev})}>0.
 \end{aligned}
 \label{eq:exactunsigned}
\end{equation}
Therefore, although the magnetic compensation condition does not lead to a complete expulsion of the magnetic field from the central horizon, we can still investigate whether the presence of the two charged black holes considerably reduces the magnitude of the magnetic field there.

We compare the central horizon with that of a Schwarzschild--Melvin black hole with the same horizon area and external magnetic field $B$. Using the coordinate $y$ introduced in the previous subsection, we can compare the magnetic fields at the same area latitude in both solutions. The comparison therefore separates the effects of the companions from those of a different horizon area or external field.

For the Schwarzschild--Melvin solution, the magnetic potential on the horizon, the normal component of the magnetic field and the magnetic flux through the northern hemisphere are given by
\begin{equation}
 \begin{aligned}
 A_\phi^{\rm SM}(y)
 &=\frac{BR_A^2(1-y^2)}
 {2[1+B^2R_A^2(1-y^2)/4]},\quad
 b_H^{\rm SM}(y)
 =-\frac{By}{[1+B^2R_A^2(1-y^2)/4]^2},\quad
 \Phi_N^{\rm SM}
 =-\frac{\pi BR_A^2}{1+B^2R_A^2/4}.
 \end{aligned}
 \label{eq:SM}
\end{equation}
Notice that, unlike our compensated solutions, the magnetic field in Schwarzschild--Melvin does not change sign within either hemisphere. Thus, the average magnitude of its normal magnetic field over the northern hemisphere is simply $|\Phi_N^{\rm SM}|/(2\pi R_A^2)$. Since both horizons have the same area, the ratio between the average magnitudes of their magnetic fields is given by $\Phi_N^{\rm abs}/|\Phi_N^{\rm SM}|$.

For the compensated solution with $d/a=40$ found above, we obtain $\Phi_N^{\rm abs}/|\Phi_N^{\rm SM}|\simeq2.22\times10^{-3}$. In other words, the presence of the two charged black holes reduces the average magnitude of the normal magnetic field on the central horizon by approximately $99.78\%$ compared with Schwarzschild--Melvin.

This suppression is not restricted to particular regions of the horizon. Using the analytical bound~\eqref{eq:pointwisebound} derived in Appendix~\ref{app:regularity}, we find that
\begin{equation}
 \frac{|b_H(y)|}{|b_H^{\rm SM}(y)|}<\frac{1}{200},
 \quad 0<|y|\leq1.
\end{equation}
At the equator, the magnetic field vanishes in both solutions, and the ratio is understood by taking its continuous limit. Hence, the magnitude of the normal magnetic field is more than $99.5\%$ smaller than in Schwarzschild--Melvin at every point away from the equator. Since the area element is the same for both horizons, the above inequality also implies that
\begin{equation}
 \frac{\displaystyle\int_{\mathcal H_c}b_H^2\,\dd\mathcal A}
 {\displaystyle\int_{\mathcal H_{\rm SM}}
 (b_H^{\rm SM})^2\,\dd\mathcal A}
 <\frac1{40000}.
 \label{eq:quadraticsuppression}
\end{equation}

\begin{figure}[h]
\centering
\includegraphics[width=\textwidth]{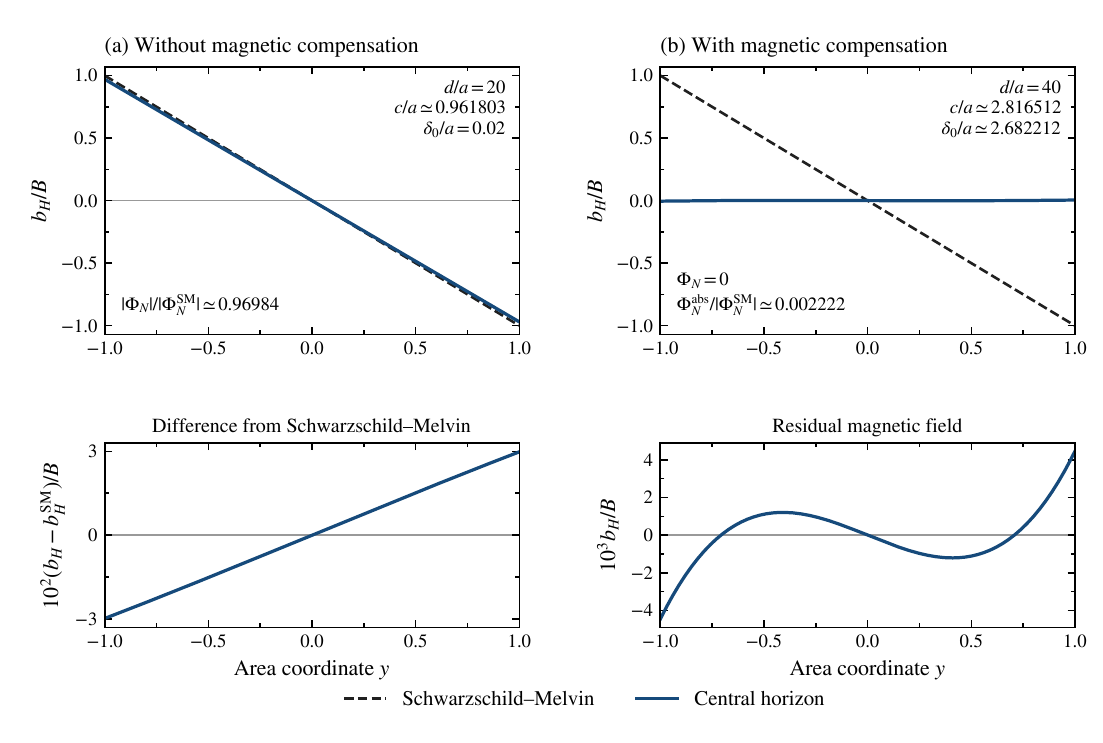}
\caption{Normal component of the magnetic field on the central horizon (solid curves), compared with the corresponding Schwarzschild--Melvin horizons with the same area and external magnetic field (dashed curves). Both configurations are in mechanical and thermal equilibrium. The left panels correspond to a solution without magnetic compensation with $d/a=20$, whereas the right panels show the compensated solution with $d/a=40$. The lower left panel shows the difference between the two magnetic fields, and the lower right panel shows the residual field on the central horizon on a smaller scale.}
\label{fig:screening}
\end{figure}

To understand the importance of imposing magnetic compensation in addition to mechanical and thermal equilibrium, in Fig.~\ref{fig:screening} we plot the normal magnetic field on the central horizon for two different configurations, together with their corresponding Schwarzschild--Melvin solutions. In the left panels, we have imposed mechanical and thermal equilibrium but not the magnetic compensation condition. In this case, the magnetic field on the central horizon differs only slightly from that of Schwarzschild--Melvin. On the other hand, in the right panels we show the compensated solution with $d/a=40$. For this solution, the magnitude of the magnetic field is considerably smaller throughout the horizon and, as shown in the lower panel, the field changes sign within each hemisphere. Thus, the existence of two magnetically charged black holes in mechanical and thermal equilibrium with the central one is not sufficient to guarantee strong magnetic screening. However, by appropriately choosing the parameters of the solution, we can almost completely suppress the magnetic field on the central horizon.

Is this strong magnetic screening accompanied by a significant deformation of the central horizon? To investigate this, we compare the induced metric~\eqref{eq:intrinsic} with that of a round sphere of the same area, which in terms of $y$ is given by
\begin{equation}
 \dd\sigma_{\rm sphere}^2=R_A^2
 \left[\frac{\dd y^2}{1-y^2}+(1-y^2)\dd\phi^2\right].
\end{equation}
Since the product of the two components of the induced metric is $R_A^4$ in both cases, it suffices to compare their azimuthal components to determine how much the horizon deviates from a round sphere. Furthermore, for a round sphere the Gaussian curvature is constant and equal to $1/R_A^2$, whereas in our solution it can vary along the horizon. Thus, using Eq.~\eqref{eq:intrinsic}, we calculate the following two quantities:
\begin{equation}
 \frac{g_{\phi\phi}|_{H_c}}{R_A^2(1-y^2)}
 =\frac{q_H(cy)}{R_A^2(1-y^2)\Lambda_H(cy)^2},\quad
 \mathcal K_H(y)=-\frac{1}{2R_A^4}\frac{\dd^2}{\dd y^2}
 \left[\frac{q_H(cy)}{\Lambda_H(cy)^2}\right].
 \label{eq:horizonshape}
\end{equation}
Both the ratio of the azimuthal components and the dimensionless Gaussian curvature $R_A^2\mathcal K_H$ are equal to unity for a round sphere. For the compensated solution shown in the right panels of Fig.~\ref{fig:screening}, we obtain the following bounds (see Appendix~\ref{app:regularity}):
\begin{equation}
 0.99888<\frac{g_{\phi\phi}|_{H_c}}{R_A^2(1-y^2)}\leq1,
 \quad 0.997<R_A^2\mathcal K_H(y)<1.005,
 \label{eq:almostround}
\end{equation}
which hold throughout the central horizon, taking the limit $y\to\pm1$ in the first ratio at the poles. Thus, even though the magnetic field on the horizon is almost completely suppressed, its Gaussian curvature differs by less than $0.5\%$ from that of a round sphere of the same area. We have therefore found a configuration in which strong magnetic screening occurs on a nonextremal black hole with an almost spherical horizon.

Although the geometry of the central horizon is very close to that of a round sphere, the geometry outside the horizon can still be considerably affected by the presence of the two outer black holes. To illustrate this, let us study circular null geodesics around the central black hole and compare them with those of Schwarzschild--Melvin (see Refs.~\cite{Junior:2021dyw,Li:2025jfq} for related studies).

Due to reflection symmetry, we can restrict ourselves to null geodesics on the equatorial plane $z=0$. Denoting the conserved energy and angular momentum of a photon by $E=-g_{tt}\dot t$ and $L=g_{\phi\phi}\dot\phi$, respectively, the null condition for a circular orbit gives $E^2/(-g_{tt})=L^2/g_{\phi\phi}$. The location of the orbit can then be determined from the radial geodesic equation. Introducing the magnitude of the impact parameter $b=|L|/E$, these two conditions can be written as
\begin{equation}
 b(\rho)=\left.\sqrt{\frac{g_{\phi\phi}}{-g_{tt}}}\right|_{z=0}
 =\left.\frac{\rho}{\Lambda^2n^2}\right|_{z=0},\quad
 \frac{\dd b}{\dd\rho}(\rho_{\rm LR})=0,
 \label{eq:equatorialLR}
\end{equation}
where $\rho_{\rm LR}$ denotes the position of the circular null orbit.

As in our comparison of the magnetic fields, we consider a Schwarzschild--Melvin black hole with the same horizon area and external magnetic field as the central black hole. Since the impact parameter also depends on the normalisation of the Killing vectors used to define $E$ and $L$, we use the same normalisation in both solutions, namely $\lim_{|z|\to\infty,\,\rho=0}(-g_{tt})=1$ and an azimuthal period of $2\pi$.

For the compensated solution with $d/a=40$, we find an inner circular null orbit at $4.89985670<\rho_{\rm LR}/a<4.89985678$, whose impact parameter is more than $10\%$ larger than that of the corresponding orbit in Schwarzschild--Melvin (see Appendix~\ref{app:regularity}). Thus, although the central horizon is almost spherical, the presence of the two outer black holes can considerably modify the propagation of light in the vicinity of the central black hole.

\subsection{Dependence of magnetic screening on the black hole separation}

So far, we have found that the magnetic field on the central horizon can be strongly suppressed for a configuration with $d/a=40$. It is then natural to ask how this effect changes when the two charged black holes are located closer to or further away from the central one. In particular, we would like to know whether the conditions of mechanical and thermal equilibrium and magnetic compensation can be satisfied simultaneously for any separation between the black holes.

Recall that once the outer rod half-length $a$ and the separation $d$ are prescribed, the two conditions in Eq.~\eqref{eq:compensatedsystem} determine the parameters $c$ and $\delta_0$, while the external magnetic field is obtained from $B=B_{\rm bal}$. Thus, taking $a$ as the unit of length, we can vary $d/a$ and solve these two equations for $c/a$ and $\delta_0/a$. Notice that changing the separation also requires changing the mass parameter $M$, the length of the central rod and the external magnetic field. We are therefore considering different static configurations in equilibrium rather than the evolution of a given configuration.

The solutions satisfying Eq.~\eqref{eq:compensatedsystem} are not unique for a given separation. For instance, for $d/a=40$, apart from the solution studied in the previous subsection, we find a second regular solution with a larger central rod and a larger mass parameter. Although the three black holes have the same temperature in each configuration, the two configurations have different temperatures, magnetic charges and external magnetic fields.

In order to compare the magnitude of the magnetic field on the central horizon for different configurations, we introduce the ratio
\begin{equation}
 \mathcal R_\Phi=\frac{\Phi_N^{\rm abs}}{|\Phi_N^{\rm SM}|}.
\end{equation}
As discussed in the previous subsection, this quantity also gives the ratio between the average magnitudes of the normal magnetic fields on the central horizon and on a Schwarzschild--Melvin horizon with the same area and external magnetic field. The smaller the value of $\mathcal R_\Phi$, the stronger the magnetic screening.

\begin{figure}[H]
 \centering
 \includegraphics[width=0.96\textwidth]{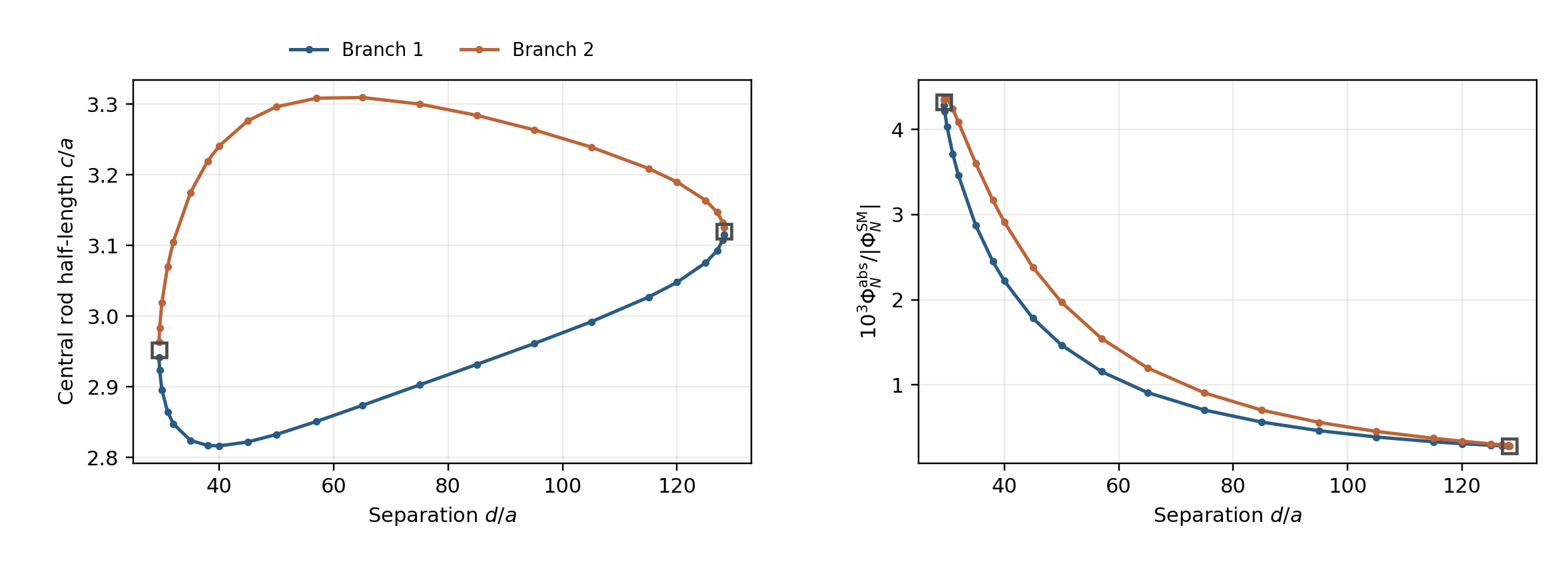}
 \caption{Central rod half-length (left) and ratio between the average magnitudes of the normal magnetic fields on the central horizon and the corresponding Schwarzschild--Melvin horizon (right) as functions of $d/a$. The two branches meet at the turning points denoted by open squares. The curves are obtained numerically, while the existence and regularity of the four configurations in Table~\ref{tab:compensatedbranches} are established in Appendix~\ref{app:regularity}.}
 \label{fig:branchdiagram}
\end{figure}

By varying $d/a$ from the two solutions found at $d/a=40$, we obtain the two branches shown in Fig.~\ref{fig:branchdiagram}. When decreasing the separation, the values of $c/a$ along the two branches approach each other until both branches meet at $d/a\simeq29.48$. Similarly, when increasing the separation, the two branches meet again at $d/a\simeq128.25$. We shall refer to these configurations as the lower and upper turning points, respectively. The parameters of these two configurations, together with those of the two solutions at $d/a=40$, are given in Table~\ref{tab:compensatedbranches}. Their existence and regularity are established in Appendix~\ref{app:regularity}.

\begin{table}[H]
 \centering
 \small
 \setlength{\tabcolsep}{4.5pt}
 \begin{tabular}{lrrrrrr}
 \hline\hline
 & $d/a$ & $c/a$ & $\delta_0/a$ & $Ba$ & $\kappa a$ & $\mathcal R_\Phi$\\
 \hline
 First solution & 40 & 2.816512 & 2.682212 & 0.00238731 & 0.07170460 & 0.00222175\\
 Second solution & 40 & 3.240651 & 3.122506 & 0.00263932 & 0.06125611 & 0.00291398\\
 Lower turning point & 29.483595 & 2.952306 & 2.792142 & 0.00437765 & 0.06362740 & 0.00432086\\
 Upper turning point & 128.247122 & 3.120129 & 3.055971 & 0.000271870 & 0.07423889 & 0.000284784\\
 \hline\hline
 \end{tabular}
 \caption{Parameters of four regular configurations satisfying mechanical and thermal equilibrium and magnetic compensation. Here $\kappa$ is the common surface gravity of the three black holes, while $\mathcal R_\Phi$ measures the magnetic screening on the central horizon relative to Schwarzschild--Melvin.}
 \label{tab:compensatedbranches}
\end{table}
Neither of the turning points corresponds to an extremal configuration. In fact, as can be seen in Table~\ref{tab:compensatedbranches}, all three horizons have a nonzero temperature at both points. Instead, the limiting values of the separation arise from imposing the three equilibrium conditions simultaneously. Close to the lower turning point, there are no nearby solutions satisfying these conditions with a smaller separation. Similarly, close to the upper turning point, there are no nearby solutions with a larger separation. This does not exclude the possibility of other branches of solutions beyond the ones found here.

Let us now study the behaviour of the temperature and magnetic field close to the turning points. To understand how the two branches meet, it is convenient to parametrise the solutions locally by $\delta_0$ rather than by $d$. As shown in Appendix~\ref{app:regularity}, the first derivative of $d$ with respect to $\delta_0$ vanishes at both turning points, while the second derivative is nonzero. Hence, close to a turning point, the difference $d-d_*$ is proportional to $(\delta_0-\delta_{0,*})^2$ at leading order, where the subscript $*$ denotes the quantities evaluated at the turning point. This explains why there are two nearby solutions for the same value of $d$, one with $\delta_0<\delta_{0,*}$ and the other with $\delta_0>\delta_{0,*}$.

Setting $a=1$ and denoting these two solutions by $\delta_{0,-}$ and $\delta_{0,+}$, respectively, we can expand the corresponding surface gravities and magnetic field ratios around the turning point. Following the calculations in Appendix~\ref{app:regularity}, we obtain
\begin{align}
 \mathcal R_{\Phi,\pm}(d)&=\mathcal R_{\Phi,*}
 \pm A_\Phi\sqrt{|d-d_*|}+\mathcal{O}(|d-d_*|),\nonumber\\
 \kappa_\pm(d)&=\kappa_*
 \mp A_\kappa\sqrt{|d-d_*|}+\mathcal{O}(|d-d_*|),
 \label{eq:foldresponse}
\end{align}
where the coefficients at the lower and upper turning points are given by
$(A_\Phi,A_\kappa)\simeq(2.45034\times10^{-4},2.15234\times10^{-3})$
and $(4.36412\times10^{-6},6.04726\times10^{-4})$, respectively.
Notice that although both the temperature and $\mathcal R_\Phi$ remain finite as $d\to d_*$, their derivatives with respect to $d$ diverge. In particular, the solution with a smaller value of $\delta_0$ close to the upper turning point has a smaller value of $\mathcal R_\Phi$ and a higher temperature than the solution at the turning point itself.

Figure~\ref{fig:branchdiagram} also shows that the magnetic screening generally becomes stronger as the separation between the black holes increases. In fact, comparing the values of $\mathcal R_\Phi$ in Table~\ref{tab:compensatedbranches}, we find that the average magnitude of the normal magnetic field relative to that of Schwarzschild--Melvin changes by more than one order of magnitude between the two turning points. Let us therefore examine in more detail the configuration corresponding to the upper turning point, for which the magnetic screening is particularly strong. Following the same procedure as in the previous subsection, we obtain
\begin{equation}
 \mathcal R_\Phi<3\times10^{-4},\quad
 |b_H(y)|<6\times10^{-4}|b_H^{\rm SM}(y)|
 \quad(0<|y|\leq1).
 \label{eq:foldscreening}
\end{equation}
Thus, the average magnitude of the normal magnetic field on the central horizon is more than $99.97\%$ smaller than in a Schwarzschild--Melvin black hole with the same horizon area and external magnetic field. Moreover, the magnitude of the field is reduced by more than $99.94\%$ at every point away from the equator, where the magnetic field vanishes in both solutions.

To see whether the stronger magnetic screening is accompanied by a larger deformation of the horizon, we calculate the quantities in Eq.~\eqref{eq:horizonshape} for this configuration and obtain
\begin{equation}
 0.99995<\frac{g_{\phi\phi}|_{H_c}}{R_A^2(1-y^2)}\leq1,
 \quad 0.9999<R_A^2\mathcal K_H(y)<1.0002.
\end{equation}
Comparing these inequalities with Eq.~\eqref{eq:almostround}, we find that the central horizon is even closer to a round sphere than in the configuration with $d/a=40$. In particular, its Gaussian curvature differs by less than $0.02\%$ from that of a round sphere of the same area. Therefore, by increasing the separation and appropriately choosing the remaining parameters of the solution, we can obtain a stronger suppression of the magnetic field while also reducing the deformation of the central horizon. Notice that the central black hole remains nonextremal throughout this comparison.

As follows from Eq.~\eqref{eq:foldresponse}, the upper turning point does not correspond to the configuration with the strongest magnetic screening, since $\mathcal R_\Phi$ decreases along one of the branches near this point. In fact, by studying the extrema of $\mathcal R_\Phi$ along this branch, we find a regular configuration with parameters
\begin{equation*}
 (d/a,c/a,\delta_0/a)\simeq(127.991575,3.107845,3.042371),
\end{equation*}
for which $\mathcal R_\Phi\simeq2.83683\times10^{-4}$. This corresponds to a local minimum of $\mathcal R_\Phi$, whose value is approximately $0.39\%$ smaller than that at the upper turning point. The existence of this minimum is established in Appendix~\ref{app:regularity}. Thus, the largest separation between the black holes need not correspond to the strongest magnetic screening.

Given the above results, one may wonder whether other configurations satisfying the three equilibrium conditions can exist for arbitrarily large separations. Although we have found two limiting values of $d/a$ for the branches studied here, it is possible to investigate the large-separation limit independently of these numerical results.

For this purpose, let us consider the limit $d/a\to\infty$, assuming that $\delta_0/a$ is a positive constant and that $c/a$ remains finite. Expanding the thermal equilibrium condition~\eqref{eq:thermal} for large values of $d$, we find
\begin{equation}
 \frac ca\longrightarrow\frac{(4a+\delta_0)^2}{16a^2}.
\end{equation}
We can then use this relation to compare the two magnetic fields required for mechanical equilibrium and magnetic compensation. Although both fields tend to zero as the separation increases, their leading contributions need not coincide. Using Eqs.~\eqref{eq:Bbalance} and \eqref{eq:Bcomp}, we obtain
\begin{equation}
 \frac{d^2}{a}(B_{\rm bal}-B_{\rm comp})
 \longrightarrow
 \frac{\delta_0^3-2a\delta_0^2-16a^2\delta_0+40a^3}
 {16a^2\sqrt{\delta_0(4a+\delta_0)}}>0.
 \label{eq:larged}
\end{equation}
To see why this expression is always positive, notice that the cubic polynomial in the numerator has a negative discriminant, $-1472a^6$, and is positive at $\delta_0=0$. Since $a>0$, its only real root is negative. Hence, for any positive value of $\delta_0/a$, the magnetic field required to keep the three black holes in mechanical equilibrium is larger than that required to cancel the magnetic flux through each hemisphere of the central horizon at sufficiently large separations. Consequently, mechanical and thermal equilibrium and magnetic compensation cannot be satisfied simultaneously in the large-separation limit considered here.

So far, we have studied how the magnetic field and the geometry of the central horizon change when varying the separation between the black holes. In doing so, we have also allowed their magnetic charges and the external magnetic field to change. Let us now investigate the thermodynamic properties of these configurations by considering variations that leave the magnetic charges and external magnetic field unchanged.

\section{Thermodynamics of the static equilibria}\label{sec:thermo}

Although we have found configurations in which the three black holes have the same temperature, it is not clear whether these configurations maximise their total entropy. In particular, one could redistribute energy between the central black hole and the two outer ones and obtain a configuration with a larger total entropy. To investigate this possibility, we first need to determine the total energy of the system and its relation to the thermodynamic quantities associated with the individual horizons. Moreover, since the external magnetic field is responsible for keeping the black holes in mechanical equilibrium, variations of this field must also be taken into account in the first law.

In this section, we first employ the Iyer--Wald formalism~\cite{Iyer:1994ys} to calculate the total energy of our solutions in the presence of the external magnetic field. We then derive the first law and the Smarr relation and use these results to investigate whether the total entropy is maximised or minimised for the different configurations found in the previous section.

\subsection{Total energy and individual horizon masses}\label{sec:horizonmasses}

In order to study the thermodynamic properties of our solutions, let us first determine the total energy of the configuration. Since our solutions are not asymptotically flat, the usual ADM definition of mass cannot be used. We shall instead employ the Iyer--Wald formalism~\cite{Iyer:1994ys}, taking the Melvin universe with the same external magnetic field $B$ as the reference space-time. For the Killing vector $\xi=\partial_t$, the variation of the corresponding Hamiltonian charge is given by
\begin{equation}
 \delta H_\xi[\mathcal S]=
 \int_{\mathcal S}\left(\delta\mathbf Q_\xi
 -\iota_\xi\boldsymbol\theta\right),
\end{equation}
where $\mathcal S$ is a closed two-dimensional surface enclosing the three black holes, $\mathbf Q_\xi$ is the Noether charge two-form and $\boldsymbol\theta$ is the symplectic potential three-form.

Since we are dealing with a magnetostatic configuration, we have $\xi^\mu A_\mu=A_t=0$, and hence the electromagnetic contribution to the Noether charge vanishes. Thus, for our solution, the Noether charge is given by
\begin{equation}
 \mathbf Q_\xi=-\frac{1}{16\pi G}{}^\star\dd\xi^\flat,
 \quad \xi^\flat=-N^2\dd t.
\end{equation}
On the other hand, both the gravitational and electromagnetic fields contribute to the symplectic potential. From the action~\eqref{eq:action}, the vector associated with $\boldsymbol\theta$ takes the form
\begin{equation}
 \theta^\mu=
 \frac{1}{16\pi G}
 \left(\nabla_\nu\mathfrak h^{\mu\nu}
 -\nabla^\mu\mathfrak h\right)
 -\frac{1}{4\pi G}F^{\mu\nu}\delta A_\nu,
\end{equation}
where $\mathfrak h_{\mu\nu}=\delta g_{\mu\nu}$ and $\mathfrak h=g^{\mu\nu}\mathfrak h_{\mu\nu}$.

Due to axial symmetry, it is convenient to express the surface integrals as line integrals in the $(\rho,z)$ plane. To do so, we consider a contour $C$ which generates the surface $\mathcal S$ when rotated around the symmetry axis. Using the metric functions $N=\Lambda n$ and $H=\Lambda h$ introduced in Sec.~\ref{sec:construction}, we have $\sqrt{-g}=\rho H^2$. Integrating over the azimuthal coordinate, we obtain the following expressions for the two contributions to the Hamiltonian charge:
\begin{align}
 \delta\int_{\mathcal S}\mathbf Q_\xi
 &=\frac{1}{4G}
 \int_C\rho\partial_i\delta\log N\,n_C^i\dd s_{\rm flat},
 \nonumber\\
 -\int_{\mathcal S}\iota_\xi\boldsymbol\theta
 &=2\pi\int_C\rho\theta_i n_C^i\dd s_{\rm flat},
\end{align}
where $i=\rho,z$, and $n_C^i$ and $\dd s_{\rm flat}$ are the outward unit normal and the line element of $C$ with respect to the flat metric $\dd\rho^2+\dd z^2$, respectively. Therefore, we can write the variation of the Hamiltonian charge as
\begin{equation}
 \delta H_\xi[C]=\frac{1}{4G}
 \int_C J_i n_C^i\dd s_{\rm flat},
 \label{eq:currentintegral}
\end{equation}
where $J_i=\rho\partial_i\delta\log N+8\pi G\rho\theta_i$.

To calculate $J_i$ explicitly, notice that the nonvanishing components of the metric variation for our solution are
\begin{equation}
 \mathfrak h^t{}_t=-\mathfrak h^\phi{}_\phi
 =2\delta\log N,\quad
 \mathfrak h^\rho{}_\rho=\mathfrak h^z{}_z
 =2\delta\log H,\quad
 \mathfrak h=4\delta\log H.
\end{equation}
Substituting these expressions into $\theta^\mu$ and taking into account that the only nonvanishing component of the electromagnetic potential is $A_\phi$, we find
\begin{equation}
 J_i=\rho\partial_i\delta\log\frac{N}{H}
 +\delta\log(NH)\partial_i\rho
 -2\rho\delta\log N\,\partial_i\log N
 -\frac{2N^2}{\rho}(\partial_iA_\phi)\delta A_\phi.
 \label{eq:chargecurrent}
\end{equation}
The first three terms correspond to the gravitational contribution, whereas the last one comes from the electromagnetic field. Notice that even if we do not vary the external magnetic field, the electromagnetic contribution is still present, since $A_\phi$ also depends on the parameters of the black holes.

Recall that before introducing the external magnetic field, the total ADM mass of our configuration was given by $M/G$. Thus, rather than calculating all the contributions to Eq.~\eqref{eq:chargecurrent} at infinity for the magnetised solution, it is convenient to determine how $J_i$ changes under the Harrison transformation. Denoting the currents of the magnetised and seed solutions by $J_i^H$ and $J_i^0$, respectively, we can calculate their difference using the metric and electromagnetic potential obtained in Sec.~\ref{sec:construction}. After some algebra, we find
\begin{equation}
 J_i^H-J_i^0=W_i\del B,\quad
 W_i=2\psi\partial_i\rho-2\rho\psi\partial_i\log n
 +\left(\frac{n^2\psi^2}{\rho}-\rho\right)\partial_i\psi.
 \label{eq:localHarrison}
\end{equation}
The Harrison transformation leaves the ratio $N/H=n/h$ unchanged. Furthermore, the terms containing variations of the seed functions cancel between the gravitational and electromagnetic contributions to $J_i^H-J_i^0$. Hence, for $\del B=0$, the two currents coincide, and the Harrison transformation does not change the variation of the Hamiltonian charge.

Let us now calculate the additional contribution that arises when the external magnetic field is varied. Using the Einstein--Maxwell equations of the seed solution, one can show that $\partial_iW_i=0$. To evaluate its contribution at infinity, we consider a semicircle of radius $R$ in the $(\rho,z)$ plane, with $\rho=R\sin\theta$ and $z=R\cos\theta$. Using the asymptotic expressions for $n$ and $\psi$ given in Eq.~\eqref{eq:seedasymptotic}, we obtain
\begin{equation}
 \lim_{R\to\infty}\int_C W_i n_C^i\dd s_{\rm flat}
 =-3Q_d\int_0^\pi\sin^3\theta\dd\theta=-4Q_d.
\end{equation}
Since the contribution from the seed solution is given by $\del M/G$, we finally find
\begin{equation}
 \del H_\xi^\infty=\frac{\del M-Q_d\del B}{G}.
 \label{eq:variation}
\end{equation}
Thus, the additional contribution to the Hamiltonian charge arising from variations of the external magnetic field is determined by the magnetic dipole coefficient $Q_d$ of the seed solution.

For $\del B=0$, Eq.~\eqref{eq:variation} can be integrated directly. To fix the integration constant, we consider the family of magnetised seed solutions before imposing the mechanical equilibrium condition. By rescaling all the lengths of the seed while keeping $B$ unchanged, we recover the Melvin universe in the limit in which $M$ vanishes. Choosing this reference space-time to have zero energy, we obtain the total energy of our three-black-hole configuration,
\begin{equation}
 E_B=\frac{M}{G}.
 \label{eq:energy}
\end{equation}
Therefore, although the Harrison transformation changes the asymptotic structure of the space-time, the energy defined in this way coincides with the ADM mass of the seed solution.

On the other hand, if we also vary $B$, Eq.~\eqref{eq:variation} cannot in general be integrated to obtain a function of the parameters of the solution. This can be seen by taking its exterior derivative in parameter space, which gives $-G^{-1}\dd Q_d\wedge\dd B$. Thus, when deriving the first law, we must distinguish between the variation of the total energy $\del E_B$ and the contribution associated with the work done by the external magnetic field, as in the thermodynamics of magnetised single black holes~\cite{Gibbons:2013dna,Astorino:2016hls}. The charge variation is not integrable even on the compensated isothermal family. Indeed, using $a$ and $d/a$ as local coordinates and taking into account that $Q_d$ scales as $a^2$ and $B$ as $a^{-1}$, we obtain
\begin{equation}
 \dd Q_d\wedge\dd B=\frac{1}{aB}\frac{\dd(Q_dB^2)}{\dd(d/a)}\,\dd a\wedge\dd(d/a).
\end{equation}
Using Eqs.~\eqref{eq:Qd} and \eqref{eq:Bcomp}, one finds that this expression is nonzero at the first compensated solution with $d/a=40$.

Having determined the total energy of the configuration, let us now calculate the gravitational mass associated with each black hole. Using the same Killing vector $\xi=\partial_t$, the gravitational Komar mass of the $i$th horizon is given by~\cite{Komar:1958wp}
\begin{equation}
 m_{H,i}^{\rm grav}
 =-\frac{1}{8\pi G}\int_{\mathcal H_i}{}^\star\dd\xi^\flat
 =\frac{\kappa_i\mathcal A_i}{4\pi G}
 =2T_iS_i,
 \label{eq:Komarhorizon}
\end{equation}
where the entropy of each black hole is
\begin{equation}
 S_i=\frac{\mathcal A_i}{4G}
 =\frac{\pi\sigma_i}{G\kappa_i}.
 \label{eq:entropy}
\end{equation}
Using the expressions for the horizon areas given in Eq.~\eqref{eq:areas}, we find
\begin{equation}
 m_{H,L}^{\rm grav}=m_{H,R}^{\rm grav}=\frac{a}{G},\quad
 m_{H,C}^{\rm grav}=\frac{c}{G}.
 \label{eq:individualKomar}
\end{equation}
As expected, since the areas and surface gravities are unchanged by the Harrison transformation, so are the gravitational Komar masses of the three horizons. In particular, these masses are simply determined by the lengths of the corresponding rods. However, recalling that $M=2a+c+\delta_0$, we find that the sum of the three gravitational masses differs from the total energy of the configuration by
\begin{equation}
 E_B-\sum_i m_{H,i}^{\rm grav}=\frac{\delta_0}{G}.
 \label{eq:massdifference}
\end{equation}
The reason for this difference is that the gravitational Komar integrals over the individual horizons do not account for all the energy associated with the electromagnetic field. In fact, as we shall see when deriving the Smarr relation in the next subsection, $\delta_0/G$ can be expressed in terms of the magnetic charges and the contribution from the external magnetic field. Thus, this quantity should not be interpreted as the binding energy of the three black holes.

Finally, since our solutions are static and purely magnetic, the angular velocities and angular momenta of the three black holes vanish,
\begin{equation}
 \Omega_i=0,\quad J_i=0,\quad i=L,C,R.
 \label{eq:staticmomenta}
\end{equation}

\subsection{First law, Smarr relation and Euclidean equilibrium}

Having determined the total energy of our configuration, let us now derive the first law of thermodynamics. Although the total magnetic charge vanishes, the two outer black holes are magnetically charged, and hence variations of their individual charges must be taken into account. Moreover, since we need an external magnetic field to keep the black holes in mechanical equilibrium, variations of this field can also contribute to the first law.

To determine the potential associated with the magnetic charge of each black hole, it is convenient to introduce the dual Maxwell field. Using the Maxwell equations for our magnetostatic solution, we can define the corresponding magnetic potential $\varphi$ through the relations
\begin{equation}
 \partial_\rho\varphi=\frac{N^2}{\rho}\partial_z A_\phi,\quad
 \partial_z\varphi=-\frac{N^2}{\rho}\partial_\rho A_\phi.
\end{equation}
The potential $\varphi$ is constant on each regular horizon. Choosing the integration constant such that $\varphi(\rho,0)=0$, we find that the potential vanishes on the central horizon, while due to reflection symmetry it takes opposite values on the two outer horizons, namely $-\varphi_R$ and $\varphi_R$ on the left and right horizons, respectively.

Recall that the magnetostatic seed was obtained from an electrostatic solution by means of electromagnetic duality. Thus, its magnetic potential $\varphi^0$ can be obtained directly from the electrostatic Ernst potential through $\varphi^0=-\Phi$. To calculate the corresponding potential after the Harrison transformation, we integrate $\partial_z\varphi$ along the symmetry axis between the central and right horizons ($c<z<d-a$). Substituting the expressions for the magnetised metric and electromagnetic potential into the above equations and taking the limit $\rho\to0$, we obtain
\begin{equation}
 \partial_z\varphi=\lambda_g^2\partial_z\varphi^0
 -B\lambda_g.
\end{equation}
Since $\varphi$ and $\varphi^0$ vanish at $z=c$, integrating the above equation from $z=c$ to $z=d-a$ allows us to relate the magnetic potentials on the right horizon before and after the Harrison transformation. We then find
\begin{equation}
 \varphi_R^0=-\frac{2Q_d}{(M-c+2a)(M+c+2d)},\quad
 \varphi_R=\lambda_g^2\varphi_R^0
 -B\lambda_g(d-a-c).
 \label{eq:potential}
\end{equation}
Furthermore, using Eqs.~\eqref{eq:Qd}, \eqref{eq:gapseed} and \eqref{eq:potential}, we obtain the following two relations:
\begin{equation}
 \psi_g\varphi_R^0=\delta_0,\quad
 Q_d=-\psi_g(d-a-c)+\frac12\psi_g^2\varphi_R^0.
 \label{eq:thermoidentities}
\end{equation}
As we shall see below, these relations are useful for deriving both the first law and the Smarr relation.

Since neither the temperatures nor the areas of the three horizons change under the Harrison transformation in our construction, we can derive the first law of the magnetised solution starting from that of the asymptotically flat seed. An important difference between these two solutions is that the seed contains two struts, which also contribute to its first law~\cite{Krtous:2019fpo,Gregory:2020mmi,Clement:2023xvq}.. For related mass variation identities in asymptotically flat electrovacuum space-times, see Ref.~\cite{Han:2026omu}. Taking into account the reflection symmetry of our solution, the first law of the seed reads
\begin{equation}
 \dd M-G\sum_iT_i\dd S_i
 =\varphi_R^0\dd\psi_g
 -2(d-a-c)\dd\log\lambda_g.
 \label{eq:seedlaw}
\end{equation}
Here the first term on the right-hand side comes from the magnetic charges of the two outer black holes, whereas the second term is associated with the work done by the two struts. Using the expressions for the temperatures and entropies of the three black holes, together with $M=2a+c+\delta_0$ and Eq.~\eqref{eq:thermoidentities}, the above equation becomes
\begin{equation}
 \dd a+\frac12\dd c+\dd\delta_0
 +a\dd\log\kappa_o+\frac{c}{2}\dd\log\kappa_c
 =\delta_0\dd\log\psi_g
 -2(d-a-c)\dd\log\lambda_g.
 \label{eq:seedlawalgebra}
\end{equation}
This relation can also be verified directly by substituting the explicit expressions for $\kappa_o$, $\kappa_c$, $\psi_g$ and $\lambda_g$. Notice that neither thermal equilibrium nor magnetic compensation is needed for this identity to hold.

Let us now determine how the two terms on the right-hand side of Eq.~\eqref{eq:seedlaw} change after introducing the external magnetic field and removing the struts. Recall that the magnetic charges of the outer black holes in the magnetised solution are $P_R=-P_L=P$. From Eqs.~\eqref{eq:Bbalance} and \eqref{eq:charges}, we have $\psi_g=2\lambda_gP$ and $\lambda_g=1+B\psi_g/2$. Differentiating these two relations, we find $\dd\log\lambda_g=\lambda_g(P\dd B+B\dd P)$. Thus, using Eqs.~\eqref{eq:potential} and \eqref{eq:thermoidentities}, we can express the magnetic and strut contributions to the first law of the seed as
\begin{equation}
 \varphi_R^0\dd\psi_g-2(d-a-c)\dd\log\lambda_g
 =2\varphi_R\dd P+Q_d\dd B.
\end{equation}
Substituting this expression into Eq.~\eqref{eq:seedlaw}, we obtain the first law of thermodynamics for our regular magnetised three-black-hole solution,
\begin{equation}
 \dd\left(\frac{M}{G}\right)
 =\sum_iT_i\dd S_i
 +\frac{2\varphi_R}{G}\dd P
 +\frac{Q_d}{G}\dd B.
 \label{eq:firstlaw}
\end{equation}
The work associated with the struts in the first law of the seed no longer appears explicitly in the above expression. Instead, we have two magnetic contributions associated with variations of the magnetic charges and the external magnetic field.

The factor of two in the second term on the right-hand side of Eq.~\eqref{eq:firstlaw} arises because the magnetic charges and their corresponding potentials have opposite signs on the two outer horizons. Thus, their contributions to the first law are equal. Within the Iyer--Wald formalism, these contributions can also be obtained by taking into account the different gauges of the electromagnetic potential required for regularity at the horizon poles~\cite{Tomimatsu:1984pw,Clement:2017otx,Clement:2019ghi}. Moreover, the last term in Eq.~\eqref{eq:firstlaw} agrees with the contribution from the external magnetic field obtained in Eq.~\eqref{eq:variation}.

It is important to emphasise that Eq.~\eqref{eq:firstlaw} holds even when the temperature of the central black hole differs from that of the two outer ones. For configurations in thermal equilibrium, the first term on the right-hand side reduces to $T\dd(\sum_iS_i)$. Thus, if we redistribute energy between the black holes without changing the total energy, the magnetic charges or the external field, the total entropy is stationary to first order. This property will be used in the next subsection to study whether our isothermal configurations maximise or minimise the total entropy.

We can also obtain the corresponding Smarr relation from Eq.~\eqref{eq:firstlaw}. To do so, consider a uniform rescaling of all the lengths of the configuration by a factor $\ell$. Under this transformation, $M$ and $P$ scale as $\ell$, the entropies as $\ell^2$ and the external magnetic field as $\ell^{-1}$. Hence, applying Euler's theorem to the first law, we obtain~\cite{Smarr:1972kt}
\begin{equation}
 \frac{M}{G}=2\sum_iT_iS_i
 +\frac{2\varphi_RP-BQ_d}{G}.
 \label{eq:Smarr}
\end{equation}
From this relation, we can understand why the total energy of the configuration differs from the sum of the gravitational Komar masses of the three horizons, as discussed in the previous subsection. Indeed, using Eqs.~\eqref{eq:individualKomar}, \eqref{eq:potential} and \eqref{eq:thermoidentities}, we find
\begin{equation}
 2G\sum_iT_iS_i=2a+c,\quad
 2\varphi_RP-BQ_d=\delta_0.
\end{equation}
Thus, the Smarr relation reduces to $M=2a+c+\delta_0$, where the contribution $\delta_0/G$ is associated with the magnetic charges of the outer black holes and the external magnetic field.

Finally, let us examine another consequence of having three black holes at the same temperature. Performing the analytical continuation $t=-i\tau$, the absence of conical singularities in the Euclidean metric at the $i$th horizon requires the Euclidean time coordinate $\tau$ to have period $2\pi/\kappa_i$. In general, if the central and outer black holes have different temperatures, we cannot choose a single period for which the Euclidean metric is regular at all three horizons. For our isothermal configurations, however, this is possible by choosing
\begin{equation}
 \tau\sim\tau+\beta,\quad \beta=\frac{2\pi}{\kappa}.
 \label{eq:beta}
\end{equation}
In the Euclidean geometry, the three horizons correspond to two-dimensional surfaces on which the Killing vector $\partial_\tau$ vanishes. These surfaces, usually referred to as bolts, have the topology of a two-sphere. Regularity at their poles follows from the same coordinate transformations discussed in Appendix~\ref{app:regularity}. Furthermore, since $h\to1$ and $\psi\to0$ at infinity, the metric function $\Lambda h$ remains bounded away from zero in the asymptotic region. Thus, infinity lies at an infinite proper distance and the Euclidean geometry is complete.

Considering an ensemble in which the inverse temperature $\beta$, the external magnetic field $B$ and the magnetic charges are prescribed, the on-shell Euclidean Hamiltonian action is given by
\begin{equation}
 I^H_{\beta,B,P}=\beta\frac{M}{G}-\sum_iS_i.
 \label{eq:Euclideanaction}
\end{equation}
The first term comes from the boundary at infinity, while each of the three horizons contributes a term equal to minus its entropy~\cite{Hawking:1995fd,Hawking:1995ap}. As in the Schwarzschild--Melvin case~\cite{Radu:2002pn}, we use the Melvin universe as the reference space-time and impose boundary conditions that preserve the magnetic fluxes. We shall use the above expression to investigate the thermodynamic properties of our solutions in the canonical ensemble.

\subsection{Extrema of the total entropy}
\label{sec:entropyextrema}

Although the three black holes are at the same temperature, their total entropy need not be a maximum. To understand this, imagine that the central black hole exchanges energy with the two outer ones, while the total energy of the configuration remains unchanged. Depending on how the entropies of the three black holes change during this redistribution of energy, we could obtain a configuration with a larger or smaller total entropy.

In order to investigate this possibility, we consider variations of our solutions that preserve reflection symmetry and mechanical equilibrium, without changing the magnetic charges or the external magnetic field. In contrast to the analysis performed in Sec.~\ref{sec:screening}, we do not impose thermal equilibrium or magnetic compensation on the neighbouring configurations. In fact, we are interested in determining how the temperature difference between the central and outer black holes changes when energy is redistributed between them. Notice that, in general, varying the length of the central rod also requires changing the length of the outer rods and the separation between the black holes in order to preserve mechanical equilibrium.

From Eqs.~\eqref{eq:Bbalance} and \eqref{eq:charges}, we have $\lambda_g=1/(1-BP)$ and $\psi_g=2\lambda_gP$. Thus, requiring $B$ and $P$ to remain unchanged is equivalent to requiring $\lambda_g$ and $\psi_g$ to remain unchanged. Expressing these quantities in terms of the parameters of the seed solution, we obtain the following two constraints:
\begin{align}
 \psi_g^2&=\frac{[(M-c)^2-4a^2](2d+M+c)}{2d-M-c},\quad
 \lambda_g^4=\frac{d^2[(d+a)^2-c^2][(d-a)^2-c^2]}
 {(d^2-a^2)[d^2-(M+c)^2/4]^2}.
 \label{eq:entropyconstraints}
\end{align}
Recall that our magnetised solutions in mechanical equilibrium are characterised by four parameters, which we can take to be $(a,c,d,M)$. The two constraints in Eq.~\eqref{eq:entropyconstraints} therefore leave two independent parameters. For the four configurations shown in Table~\ref{tab:compensatedbranches}, we find that the Jacobian of these constraints with respect to $a$ and $d$, treating $c$ and $M$ as independent parameters, is nonsingular. Hence, from the implicit-function theorem, we can express $a$ and $d$ locally as functions of $c$ and $M$. This is particularly convenient since we can now vary the length of the central rod and the total energy of the configuration independently, while preserving the magnetic charges and external magnetic field.

Let us denote by $D_c$ and $D_M$ the derivatives with respect to $c$ and $M$ along this family of solutions. Unlike the ordinary partial derivatives, these derivatives must also account for the corresponding variations of $a$ and $d$. Differentiating Eq.~\eqref{eq:entropyconstraints} with respect to $c$ and $M$, we obtain
\begin{equation}
 \begin{pmatrix}
 \partial_a\psi_g^2&\partial_d\psi_g^2\\
 \partial_a\lambda_g^4&\partial_d\lambda_g^4
 \end{pmatrix}
 \begin{pmatrix}
 D_i a\\ D_i d
 \end{pmatrix}
 =-
 \begin{pmatrix}
 \partial_i\psi_g^2\\ \partial_i\lambda_g^4
 \end{pmatrix},
 \quad i=c,M,
 \label{eq:entropyderivatives}
\end{equation}
where the ordinary partial derivatives are calculated before imposing the two constraints. Solving the above equations gives the corresponding changes in $a$ and $d$ when either $c$ or $M$ is varied. Since the regularity conditions also hold in a neighbourhood of each configuration, these variations describe neighbouring regular solutions in mechanical equilibrium.

Let us first study the microcanonical ensemble, in which the total energy remains unchanged. It is convenient to denote the sum of the entropies of the two outer black holes by $S_{\rm out}=S_L+S_R$, so that the total entropy is $S_{\rm tot}=S_c+S_{\rm out}$. Using the first law~\eqref{eq:firstlaw} with $\dd B=\dd P=0$, we obtain
\begin{equation}
 \dd S_{\rm tot}=\frac{\dd M}{GT_c}
 +\left(1-\frac{T_o}{T_c}\right)\dd S_{\rm out},
 \quad
 S_{\rm out}=\frac{2\pi a}{G\kappa_o},
 \quad S_c=\frac{\pi c}{G\kappa_c}.
 \label{eq:entropyredistribution}
\end{equation}
The first term on the right-hand side vanishes since the total energy is constant in this ensemble. Furthermore, if the three black holes are at the same temperature, the second term also vanishes. Thus, as expected, thermal equilibrium corresponds to a stationary point of the total entropy, i.e. $D_cS_{\rm tot}=0$.

To determine whether the total entropy has a local maximum or minimum at this point, we need to calculate its second derivative with respect to $c$. Differentiating Eq.~\eqref{eq:entropyredistribution} once more and imposing thermal equilibrium after taking the derivative, we find
\begin{equation}
 D_c^2S_{\rm tot}
 =-\frac{D_c(\kappa_o-\kappa_c)}{\kappa_c}
 D_cS_{\rm out}.
 \label{eq:entropysecond}
\end{equation}
Notice that the sign of the second derivative of the total entropy depends on how the temperature difference between the central and outer black holes changes when their entropies are varied. For $D_c^2S_{\rm tot}<0$, any sufficiently small nonzero variation of $c$ decreases the total entropy, and hence the isothermal configuration corresponds to a local maximum. On the other hand, if $D_c^2S_{\rm tot}>0$, the total entropy increases under such variations and the configuration corresponds to a local minimum. Both quantities appearing on the right-hand side of Eq.~\eqref{eq:entropysecond} can be calculated explicitly from Eqs.~\eqref{eq:kappao}, \eqref{eq:kappac} and \eqref{eq:entropyderivatives}.

Let us now consider the canonical ensemble. In this case, we allow the configuration to exchange energy with its surroundings while prescribing the temperature of the latter. Thus, in addition to redistributing energy between the three black holes, we can also vary the total energy of the configuration. A local maximum of the total entropy in the microcanonical ensemble does not necessarily correspond to a thermodynamically stable configuration in the canonical ensemble.

To study this question, we consider the thermodynamic potential $\beta M/G-S_{\rm tot}$ on the same family of regular static solutions with constant $B$ and $P$. For an isothermal configuration with $\beta=2\pi/\kappa_c$, this quantity coincides with the Euclidean action given in Eq.~\eqref{eq:Euclideanaction}, and its first derivatives with respect to both $c$ and $M$ vanish. Notice that the neighbouring configurations considered in this calculation need not have a regular Euclidean geometry with the same period $\beta$.

Since the total energy can now vary, it is not sufficient to calculate only the second derivative with respect to $c$. We must also take into account variations of $M$ and the mixed derivatives. Using Eq.~\eqref{eq:entropyredistribution}, we obtain the Hessian of $\beta M/G-S_{\rm tot}$ at thermal equilibrium,
\begin{equation}
 \mathcal H_{ij}
 =\frac{2\pi}{G\kappa_c^2}(D_i\kappa_c)\delta_{jM}
 +\frac{D_i(\kappa_o-\kappa_c)}{\kappa_c}
 D_jS_{\rm out},
 \quad i,j=c,M,
 \label{eq:canonicalhessian}
\end{equation}
where $\mathcal H_{cc}=-D_c^2S_{\rm tot}$. In order for the configuration to be a local minimum of the canonical thermodynamic potential at quadratic order, the above matrix must be positive definite. In particular, if $\det\mathcal H<0$, its two eigenvalues have opposite signs and the configuration corresponds to a saddle point.

In Table~\ref{tab:entropyextrema}, we present the values of the second derivative of the total entropy and the determinant of the canonical Hessian for the four configurations studied in Sec.~\ref{sec:screening}. We also include two additional configurations for which the second derivative of the total entropy vanishes, which we shall discuss below.

\begin{table}[h]
 \centering
 \begin{tabular}{lrrrr}
 \hline\hline
 & $d/a$ & $c/a$ & $(G/\pi)D_c^2 S_{\rm tot}$
 & $(G/\pi)^2\det\mathcal H$\\
 \hline
 First solution & 40 & 2.816512 & $2.56710$ & $-46.21041$\\
 Second solution & 40 & 3.240651 & $-1.53503$ & $-84.35449$\\
 Lower turning point & 29.483595 & 2.952306 & $0.79204$ & $-62.21746$\\
 Upper turning point & 128.247122 & 3.120129 & $0.81224$ & $-60.03803$\\
 First marginal point & 30.349001 & 3.040328 & $0$ & $-69.84954$\\
 Second marginal point & 117.767259 & 3.198858 & $0$ & $-67.16749$\\
 \hline\hline
 \end{tabular}
 \caption{Second derivative of the total entropy in the microcanonical ensemble and determinant of the Hessian of the canonical thermodynamic potential. In both cases, the magnetic charges and external magnetic field remain unchanged under the variations. We use $a=1$ for each configuration, although $a$ is allowed to vary when calculating the derivatives. The signs of these quantities and the existence of the two marginal configurations are established in Appendix~\ref{app:regularity}.}
 \label{tab:entropyextrema}
\end{table}

Although the two configurations with $d/a=40$ satisfy the same equilibrium and magnetic compensation conditions, their thermodynamic properties differ. The solution with a smaller central black hole corresponds to a local minimum of the total entropy, whereas the solution with a larger central black hole corresponds to a local maximum. Recall that these two solutions have different total energies, magnetic charges and external fields. Thus, we are studying the extrema of the entropy in the neighbourhood of each configuration separately, rather than comparing their absolute values of the total entropy.

As can also be seen from Table~\ref{tab:entropyextrema}, the configurations corresponding to the lower and upper turning points are local minima of the total entropy. Furthermore, for all four configurations, the determinant of the canonical Hessian is negative. Hence, although we have found a configuration that locally maximises the total entropy in the microcanonical ensemble, none of these four configurations corresponds to a local minimum of the canonical thermodynamic potential.

To understand the difference between the thermodynamic properties of the two solutions at $d/a=40$, let us also calculate their heat capacities. For this purpose, we consider configurations in thermal equilibrium in which the total energy can vary while the magnetic charges and external magnetic field remain unchanged. The condition of thermal equilibrium can be written as $D_cS_{\rm tot}=0$. For $\mathcal H_{cc}\ne0$, differentiating this condition along the curve of thermal equilibrium allows us to express the variation of $c$ in terms of that of $M$. We then obtain $\dd^2S_{\rm tot}/\dd M^2=-\det\mathcal H/\mathcal H_{cc}$. Since the first law along this curve gives $\dd S_{\rm tot}/\dd M=1/(GT)$, the heat capacity of the configuration is given by
\begin{equation}
 C_{B,P}\equiv\left.\frac{\dd(M/G)}{\dd T}\right|_{B,P}
 =\frac{\mathcal H_{cc}}{G^2T^2\det\mathcal H}.
\end{equation}
For the first and second solutions with $d/a=40$, we obtain $GC_{B,P}/(\pi a^2)\simeq43.22$ and $-19.40$, respectively. Thus, although the first solution has positive heat capacity, its total entropy can increase when energy is redistributed between the black holes without changing the total energy. In contrast, the second solution locally maximises the total entropy under such redistributions but has negative heat capacity when the total energy is allowed to vary along the curve of thermal equilibrium. This explains why both solutions correspond to saddle points of the canonical thermodynamic potential, despite their different thermodynamic properties.

The local entropy maximum at $d/a=40$ and the minima at the two turning points suggest looking for the configurations where the second derivative of the total entropy changes sign along the compensated branches.

We therefore return to the compensated family studied in Sec.~\ref{sec:screening} and look for configurations satisfying $D_c^2S_{\rm tot}=0$. Since $D_cS_{\rm out}\ne0$ in the neighbourhoods considered here, from Eq.~\eqref{eq:entropysecond} this condition reduces to $D_c(\kappa_o-\kappa_c)=0$. Using Eq.~\eqref{eq:entropyderivatives}, we can express this condition in terms of ordinary partial derivatives as
\begin{equation}
 \left.
 \det\frac{\partial(\psi_g^2,\lambda_g^4,\kappa_o-\kappa_c)}
 {\partial(a,d,c)}
 \right|_M=0.
 \label{eq:entropymarginal}
\end{equation}
Solving this equation together with Eq.~\eqref{eq:compensatedsystem}, we find two regular configurations with parameters
\begin{align}
 (c/a,\delta_0/a,d/a)&\simeq
 (3.04032793,2.88422231,30.34900110),\nonumber\\
 (c/a,\delta_0/a,d/a)&\simeq
 (3.19885763,3.14072452,117.76725943).
\end{align}
At both configurations, the Jacobian of the two equations in Eq.~\eqref{eq:compensatedsystem} with respect to $c/a$ and $\delta_0/a$ is nonsingular, so we can vary $d/a$ in a neighbourhood of these points. Calculating the derivative of $D_c^2S_{\rm tot}$ with respect to $d/a$ along the compensated branches, we find that it is negative at the first configuration and positive at the second one. Therefore, these two configurations separate regions of the branch where the total entropy is a local maximum from regions where it is a local minimum.

Let us also examine the heat capacity of the configuration at these two points. Since $\mathcal H_{cc}=0$ and $\det\mathcal H<0$, we have $\det\mathcal H=-\mathcal H_{cM}^2$, and hence $\mathcal H_{cM}\ne0$. Thus, we can parametrise the curve of thermal equilibrium by $c$ while keeping $B$ and $P$ unchanged. Differentiating the condition $D_cS_{\rm tot}=0$ and using the first law, we obtain
\begin{equation}
 \frac{\dd M}{\dd c}=-\frac{\mathcal H_{cc}}{\mathcal H_{cM}},\quad
 \frac{\dd T}{\dd c}=-\frac{GT^2\det\mathcal H}{\mathcal H_{cM}}.
\end{equation}
At both marginal points, $\dd M/\dd c=0$, whereas $\dd T/\dd c\ne0$. Consequently, the heat capacity $C_{B,P}=\dd(M/G)/\dd T$ vanishes at these two configurations, even though all three black holes have a nonzero temperature. Moreover, since $\det\mathcal H$ remains negative in their neighbourhoods, the change in the sign of the second derivative of the total entropy is accompanied by a change in the sign of the heat capacity.

Notice that neither of these configurations coincides with the turning points found in Sec.~\ref{sec:screening}, located at $d/a\simeq29.48$ and $d/a\simeq128.25$. The reason for this difference is that we are considering two different types of variations. The turning points arise when varying the separation while imposing mechanical and thermal equilibrium and magnetic compensation, whereas the entropy derivatives are taken by redistributing energy between the black holes while preserving the total energy, magnetic charges and external field. Thus, there is no reason for these two types of critical points to occur at the same separation.

Finally, recall that in the above analysis we have preserved the reflection symmetry of the configuration. In particular, this implies that the entropies of the two outer black holes vary in the same way. Whether the solution that locally maximises the total entropy remains a maximum when the three black holes can exchange energy independently is an interesting question for future investigations. Another important question is whether the different thermodynamic properties found here are related to the dynamical stability of these configurations.

\section{Conclusions}\label{sec:conclusions}

In this work, we have constructed new exact static solutions of the Einstein--Maxwell equations describing three nonextremal black holes in equilibrium in an external magnetic field. We have considered a reflection-symmetric configuration in which two black holes with opposite magnetic charges surround a magnetically neutral one. By employing the Ernst formalism and the Harrison transformation, we have obtained the metric and electromagnetic potential in closed algebraic form. We have shown that a single external magnetic field can remove the two struts between the black holes and that the remaining parameters of the solution can be chosen such that all three black holes have the same nonzero temperature. For the configurations studied in this work, we have also established the regularity of the geometry and the electromagnetic field outside and across the three horizons.

The external magnetic field required for mechanical equilibrium can also compensate the magnetic field produced by the two charged black holes on the central horizon. In particular, we have found configurations for which the net magnetic flux through each hemisphere of the central horizon vanishes. In contrast to the magnetic flux expulsion that can occur on extremal horizons, the normal magnetic field in our solutions does not vanish identically and changes sign within each hemisphere. By comparing our central black hole with a Schwarzschild--Melvin black hole with the same horizon area and external magnetic field, we have shown that the average magnitude of the normal magnetic field can be reduced by more than $99.97\%$. Despite this strong magnetic screening, the central black hole remains nonextremal and its horizon is almost spherical. The presence of the two outer black holes can nevertheless considerably modify the geometry outside the central horizon, as illustrated by the difference of more than $10\%$ in the impact parameter of the inner equatorial circular null orbit for one of our solutions.

We have also studied how the magnetic screening depends on the separation between the black holes. We have found two branches of solutions satisfying mechanical and thermal equilibrium and magnetic compensation, which meet at two different values of the separation. Neither of these limiting configurations corresponds to an extremal black hole. Furthermore, the configuration with the strongest magnetic screening in the neighbourhood of the upper turning point does not correspond to the largest separation. It would be interesting to determine whether other branches of solutions exist and whether the magnetic field on the central horizon can be suppressed even further.

Regarding the thermodynamic properties of our solutions, we have derived the first law and the Smarr relation, taking into account the magnetic charges of the individual black holes and the work associated with the external magnetic field. We have shown that the energy of the magnetised configuration coincides with the ADM mass of the asymptotically flat seed when the external magnetic field is prescribed. The two compensated configurations with $d/a=40$ have different thermodynamic properties. In fact, when redistributing energy between the central black hole and the two outer ones while preserving reflection symmetry, the total energy, the magnetic charges and the external magnetic field, one configuration locally maximises the total entropy, whereas the other locally minimises it. We have also found two configurations at which the second derivative of the total entropy and the heat capacity vanish, which do not coincide with the turning points mentioned above. Moreover, although one of the solutions locally maximises the total entropy in the microcanonical ensemble, both solutions correspond to saddle points of the canonical thermodynamic potential.

Relaxing the reflection symmetry of our solutions would allow us to investigate whether the local maximum of the total entropy persists when the three black holes can exchange energy independently. This could also help us to understand the relation between the thermodynamic properties found here and the dynamical stability of the solutions. In this regard, the symmetry of the reduced action~\eqref{eq:axialreduction} under the Harrison transformation could be useful for studying time-dependent perturbations. In this context, a related magnetising transformation has recently been employed to construct dynamical black hole solutions in Einstein--Maxwell theory coupled to a scalar field~\cite{BenAchour:2026zui}.

A generalisation of our solutions to rotating black holes would also allow us to study the effect of magnetic screening in the presence of rotation. Since the extraction of rotational energy through the Blandford--Znajek mechanism depends on the magnetic field threading the horizon~\cite{Blandford:1977ds,Penna:2014aza}, a strong suppression of this field could affect the formation of jets. Although the configurations considered here are not intended to describe astrophysical systems, it would be interesting to investigate whether a similar suppression of the magnetic field can occur when the magnetic field opposing the external one is produced by a magnetised neutron star or by currents in the surrounding plasma. The suppression of magnetic flux in such systems has recently been investigated in the test-field approximation~\cite{Zhakipova:2026hac}. Our results show that strong magnetic screening can also occur on nonextremal horizons when the gravitational effects of the electromagnetic field are fully taken into account.

\section*{Acknowledgements}
This work is supported by IBS under the project code IBS-R018-D3. The author used ChatGPT (OpenAI 6.2) to assist with symbolic calculations, independently verified the results, and takes full responsibility for the accuracy and integrity of the article.

\appendix

\titleformat{\section}
 {\normalfont\small\bfseries\centering}
 {Appendix~\thesection.}{1em}{}

\section{Algebraic reconstruction}\label{app:reconstruction}\label{app:determinants}

We first explain how to remove the roots $\beta_i$ of $D(z)$ from the determinant representation of Refs.~\cite{Ruiz:1995uh,Dulac:2024cso}. This is useful because the resulting determinants are polynomials in the six distances $r_k$, whose signs and derivatives can be studied directly. The residues of the axis potentials are $e_i=E(\beta_i)/D'(\beta_i)$ and $f_i=Q_d\beta_i/D'(\beta_i)$. The signs of $D(\alpha_k)$ are $(+,+,-,-,+,+)$ in the domain~\eqref{eq:domain}. Thus there is one root in each of $(-\infty,\alpha_1)$, $(\alpha_2,\alpha_3)$ and $(\alpha_4,\alpha_5)$; all three roots are real and distinct.

The original determinants for $E_\pm$ and $\mathfrak I$ are
\begin{equation}
 \det\begin{pmatrix}1 &[1]\\ [\pm1]&[r_k/(\alpha_k-\beta_i)]\\ [0]&[(e_i+2f_i \Phi_{\rm ax}(\alpha_k))/(\alpha_k-\beta_i)]\end{pmatrix},\quad
 \det\begin{pmatrix}0&0&[\Phi_{\rm ax}(\alpha_k)]\\ z&1&[1]\\ [-\beta_i]&[-1]&[r_k/(\alpha_k-\beta_i)]\\ [e_i]&[0]&[(e_i+2f_i \Phi_{\rm ax}(\alpha_k))/(\alpha_k-\beta_i)]\end{pmatrix}.
\end{equation}
The brackets denote blocks with $i=1,2,3$ and $k=1,\ldots,6$. For $\mathfrak F$ one replaces the first row of $E_-$ by $(0,\Phi_{\rm ax}(\alpha_1),\ldots,\Phi_{\rm ax}(\alpha_6))$, where $\Phi_{\rm ax}(z)=Q_dz/D(z)$. The upper left entry of the magnetic determinant vanishes because the seed has no total charge ($\sum_i f_i=0$).

Using $D(\beta_i)=0$, we have
\begin{equation}
 \frac{1}{\alpha_k-\beta_i}=\frac{\beta_i^2+(M+\alpha_k)\beta_i+C+M\alpha_k+\alpha_k^2}{D(\alpha_k)}.
\end{equation}
Multiplying each endpoint column by $w_k=\alpha_kD(\alpha_k)$ and the last three rows by $D'(\beta_i)$, we obtain
\begin{equation}
 \frac{w_k}{\alpha_k-\beta_i}=\sum_{j=0}^2\beta_i^j(A_j)_k,\quad
 \frac{D'(\beta_i)w_k[e_i+2f_i \Phi_{\rm ax}(\alpha_k)]}{\alpha_k-\beta_i}=\sum_{j=0}^2\beta_i^j(C_j)_k,
\end{equation}
where the second relation uses Eq.~\eqref{eq:spectral}. The two blocks can now be multiplied by the inverse Vandermonde matrix $V_{ij}=\beta_i^{j-1}$, leaving the rows in Eq.~\eqref{eq:detrows}. In the magnetic determinant, the extra entries $-\beta_i$ and $E(\beta_i)$ become $(0,-1,0)^T$ and $(-2D_0,0,-2M)^T$, respectively. Since $\det(V)^2=-\prod_iD'(\beta_i)$, the combined determinant factor is $-1/\prod_kw_k$. This gives Eqs.~\eqref{eq:detmatrices}--\eqref{eq:detK}, including the normalisation $K$, for which the upper block has $r_k$ replaced by unity.

On each segment of the symmetry axis, we can evaluate the determinants by setting $r_k=|z-\alpha_k|$. In this way, we find that $\mathscr B=0$ on the three rods and $E_+=\mathfrak F=0$ on the central rod. On the two segments between the horizons, we obtain the expressions for $\psi_g$ and $e^{2k_g}$ given in Eq.~\eqref{eq:gapseed}. In particular, $e^{k_g}$ decreases as $M$ increases when $a,c,d$ are unchanged, and is bounded above by its vacuum value
\begin{equation}
 \left.e^{k_g}\right|_{M=2a+c}=\frac{d^2-a^2}{d^2}\frac{d^2-(a+c)^2}{d^2-(a-c)^2}<1.
\end{equation}
Hence $\lambda_g>1$ and $B_{\rm bal}>0$ for the chosen sign of $Q_d$.

\section{Further details on the solutions}\label{app:regularity}

In this appendix, we establish the existence and regularity of the equilibria considered in the main text and explain how we obtain the bounds on their physical properties. We use interval arithmetic to enclose exact roots and bound functions over entire regions rather than at isolated points.

\subsection{Existence of the equilibria and turning points}

Taking $a=1$, we have $M=2+c+\delta_0$ and $0<\delta_0<2(d-1-c)$. Let $F_T(c,\delta_0,d)$ denote the left-hand side of Eq.~\eqref{eq:thermal} minus its right-hand side. After imposing mechanical equilibrium, the conditions for thermal equilibrium and magnetic compensation can be written as
\begin{equation}
 F_T=0,\quad F_C\equiv\left(1+\frac{B_{\rm comp}\psi_g}{2}\right)^4-\lambda_g^4=0.
 \label{eq:foldalgebra}
\end{equation}
The second equation is equivalent to $B_{\rm comp}=B_{\rm bal}$ on the positive branch. Substitution of Eqs.~\eqref{eq:gapseed}, \eqref{eq:Bbalance} and \eqref{eq:Bcomp} gives a rational expression for $F_C$, which we use to calculate the interval bounds.

For the two compensated solutions with $d=40$, we solve Eq.~\eqref{eq:foldalgebra} for $c$ and $\delta_0$. For the example without magnetic compensation, we prescribe $d=20$ and $\delta_0=0.02$ and solve only $F_T=0$ for $c$. The remaining configurations require an additional equation to determine $d$, as discussed below.

To establish that the numerical equilibria correspond to exact roots, we use the Krawczyk method. Let $\bm F$ be the system of equations to be solved, $\bm x_0$ an approximate root and $Y$ an approximate inverse of its Jacobian. We consider the map
\begin{equation}
 \bm x\longmapsto\bm x-Y\bm F(\bm x).
\end{equation}
If this map is a contraction of a closed region into itself, it has a unique fixed point there, which is an exact root of $\bm F=0$ when $Y$ is nonsingular.

For the unknown parameters, we take intervals of radius $10^{-12}$ centred on the values in Table~\ref{tab:regularitybounds}, with the prescribed parameters treated as exact. Using rational interval arithmetic with outward rounding, we find $\|Y\bm F(\bm x_0)\|_\infty<4\times10^{-15}$ and $\|\mathbf1-YD\bm F\|_\infty<6\times10^{-7}$ throughout each region. The latter inequality ensures both that the map is a contraction and that $Y$ is nonsingular. The image of any point differs from $\bm x_0$ by less than $4\times10^{-15}+6\times10^{-7}\times10^{-12}<10^{-12}$ in the maximum norm. Thus, there is a unique exact root within each of the stated regions.

To determine the turning points of $d$ along the compensated curve, we supplement the two equilibrium equations with
\begin{equation}
 \det\frac{\partial(F_T,F_C)}{\partial(c,\delta_0)}=0.
\end{equation}
The interval test gives a root near each of the turning points in Table~\ref{tab:compensatedbranches}. At both points $\partial_cF_T\ne0$, so we can solve $F_T=0$ locally for $c=c(\delta_0,d)$. Writing $\widehat F_C(\delta_0,d)=F_C(c(\delta_0,d),\delta_0,d)$, we have $\partial_{\delta_0}\widehat F_C=0$ and $\partial_d\widehat F_C\ne0$ at both points. Expanding $\widehat F_C=0$ about either point gives
\begin{equation}
 d-d_*=-\frac{\partial_{\delta_0}^2\widehat F_C}{2\partial_d\widehat F_C}(\delta_0-\delta_{0,*})^2+\mathcal O((\delta_0-\delta_{0,*})^3).
 \label{eq:foldnormal}
\end{equation}
The derivatives on the right-hand side are evaluated at the corresponding turning point. The interval bounds give $(\partial_d\widehat F_C,\partial_{\delta_0}^2\widehat F_C)$ with signs $(+,-)$ at the lower point and $(-,-)$ at the upper one. Thus, locally, the separation has a minimum at the first point and a maximum at the second one.

The temperature and flux ratio near a turning point follow by differentiating along the thermal family with $d$ unchanged. For any quantity $\mathcal O$, this derivative is
\begin{equation}
 D_{\delta_0}\mathcal O=\partial_{\delta_0}\mathcal O-\frac{\partial_{\delta_0}F_T}{\partial_cF_T}\partial_c\mathcal O.
\end{equation}
At both turning points, the interval bounds give $D_{\delta_0}\kappa<0$ and $D_{\delta_0}\mathcal R_\Phi>0$. Inverting Eq.~\eqref{eq:foldnormal}, we recover the square-root dependence in Eq.~\eqref{eq:foldresponse}, with coefficients $|D_{\delta_0}\mathcal O|/\sqrt{|\partial_{\delta_0}^2\widehat F_C/(2\partial_d\widehat F_C)|}$. The curves joining the two turning points in Fig.~\ref{fig:branchdiagram} are obtained by numerical continuation.

For the configuration with the local minimum of $\mathcal R_\Phi$, the third equation to be solved with Eq.~\eqref{eq:foldalgebra} is instead
\begin{equation}
 \det\frac{\partial(F_T,F_C,\mathcal R_\Phi)}{\partial(c,\delta_0,d)}=0.
\end{equation}
Dividing this determinant by $\det[\partial(F_T,F_C)/\partial(c,\delta_0)]$, which is nonzero in the corresponding neighbourhood, gives $\dd\mathcal R_\Phi/\dd d$ along the compensated curve. The interval test establishes the existence of the stationary point reported in Sec.~\ref{sec:screening} and the positivity of its second derivative (approximately $8.43\times10^{-6}$). It is therefore a local minimum. Interval continuation connects it locally to the upper turning point. For the two marginal entropy configurations, the third equation is Eq.~\eqref{eq:entropymarginal}; we discuss the signs of the corresponding derivatives below.

\subsection{Regularity of the exterior and horizons}

To exclude zeros of the lapse and singularities of the metric~\eqref{eq:metric} away from the horizons, we need $E_->0$ and $\mathscr B>0$. In this subsection, we write the determinants as polynomials in the distances $r_k$,
\begin{equation}
 E_-=T+U,\quad E_+=T-U,\quad \mathfrak F=V,\quad \mathscr B=T^2-U^2+V^2,
 \label{eq:polynomialfields}
\end{equation}
where $T$ is a cubic polynomial and $U$ and $V$ are quadratic polynomials in the distances. Each term involves distinct distances. For the parameter intervals in Table~\ref{tab:regularitybounds}, all the coefficients of $T$ and $U$ are positive. Since at most one distance can vanish at any point, this establishes $E_->0$ throughout the exterior, including the horizon rods and their endpoints.

On the horizon rods, $\mathscr B$ vanishes, whereas on the ordinary axis $\mathscr B=K^2e^{2k}\prod_k r_k>0$. Hence, close to the axis, it suffices to show that $\mathscr B$ increases with $\rho^2$. Using $\partial_{\rho^2}r_k=1/(2r_k)$, we obtain
\begin{align}
 \partial_{\rho^2}\mathscr B&=\frac{P(\bm r)}{\prod_k r_k},\label{eq:app-monotonic}\\
 P(\bm r)&=\sum_k\left(\prod_{l\ne k}r_l\right)\left(T\partial_{r_k}T-U\partial_{r_k}U+V\partial_{r_k}V\right),
 \label{eq:app-P}
\end{align}
where $P(\bm r)$ is a polynomial whose positivity ensures that $\mathscr B$ increases away from the axis.

We divide the exterior into two regions. Far from the black holes, the cubic polynomial $T$ dominates over the quadratic polynomial $U$. Denoting their coefficients by $t_{ijk}$ and $u_{ij}$, with increasing indices and extended symmetrically, we have, whenever all $r_k\geq R_0$,
\begin{equation}
 T\geq\frac{R_0}{3}\sum_{i<j}r_ir_j\sum_{k\ne i,j}t_{ijk}.
\end{equation}
This follows by distributing each cubic term among its three quadratic factors. Hence, a sufficient condition for $T>U$, and therefore $\mathscr B>0$, is
\begin{equation}
 R_0\sum_{k\ne i,j}t_{ijk}>3u_{ij},\quad i<j.
\end{equation}
For each configuration, Table~\ref{tab:regularitybounds} gives a value of $R_0$ for which these inequalities hold. In particular, the coefficients of $T$ and $U$ are all greater than $0.02$, while the differences between the two sides of these inequalities are greater than $0.06$ in the units $a=1$.

To study the region close to the black holes, we use reflection symmetry and consider the rectangle $0\leq\rho\leq R_0$, $0\leq z\leq Z_0$, where $Z_0>d+1+R_0$. Outside this rectangle (and its reflection), all distances $r_k$ are at least $R_0$, so the preceding argument applies. Inside the rectangle, we bound $P(\bm r)$ in Eq.~\eqref{eq:app-P} using rational intervals for the distances and the polynomial coefficients. If the lower bound over a rectangle is not positive, we divide it into two equal parts along its longest side and repeat the calculation on both parts. This procedure tests entire spatial regions, including the axis and rod endpoints.

For all eight configurations, the subdivisions cover the original rectangle and give $P(\bm r)>4\times10^{14}$ for $a=1$. Integrating $\partial_{\rho^2}\mathscr B$ from the axis and combining this result with the large-distance bounds establishes $\mathscr B>0$ throughout the exterior away from the rods. The Harrison factor is positive by Eq.~\eqref{eq:Lambda} away from the axis, and by the balance condition on the ordinary axis. These strict bounds also hold for sufficiently small variations of the parameters. They establish regularity for the configurations in the table and their balanced neighbours, not necessarily for the entire branches obtained by numerical continuation.

\begin{table}[h]
 \centering
 \setlength{\tabcolsep}{3pt}
 \begin{tabular}{lrrrrr}
 \hline\hline
 Configuration & $d$ & $c$ & $\delta_0$ & $(R_0,Z_0)$ & Rectangles\\
 \hline
 Without compensation
 & 20 & 0.96180269987656268 & 0.02 & $(10,32)$ & 14\\
 First solution
 & 40 & 2.8165122497356737 & 2.6822117847296113 & $(15,57)$ & 18\\
 Second solution
 & 40 & 3.2406506422743397 & 3.1225061902686672 & $(20,62)$ & 20\\
 Lower turning point
 & 29.483595492684145 & 2.9523057095072362 & 2.7921418685838596 & $(15,47)$ & 22\\
 Upper turning point
 & 128.24712186982482 & 3.1201289060254706 & 3.0559711379737279 & $(20,151)$ & 12\\
 Minimum of $\mathcal R_\Phi$
 & 127.99157453430359 & 3.1078454988829934 & 3.0423707249927495 & $(20,150)$ & 14\\
 First marginal point
 & 30.349001100478012 & 3.040327928447092 & 2.8842223082856761 & $(15,48)$ & 22\\
 Second marginal point
 & 117.76725943310642 & 3.1988576252282808 & 3.1407245196363081 & $(20,140)$ & 11\\
 \hline\hline
 \end{tabular}
 \caption{Parameter values at the centres of the intervals and spatial regions used to establish existence and regularity. Prescribed parameters are treated as exact and we set $a=1$. The last column gives the number of rectangles covering the region $0\leq\rho\leq R_0$, $0\leq z\leq Z_0$ after subdivision, on each of which $P(\bm r)$ has a positive lower bound.}
 \label{tab:regularitybounds}
\end{table}

We still need to show that each rod is a regular horizon. In the prolate coordinates of Eq.~\eqref{eq:prolate}, the distances to its two endpoints are $\sigma_i(x\pm y)$. Denote by $\mathcal Q_i$ the product of the other four distances, which are positive and analytic near the rod. Since $\mathscr B$ vanishes at $x=1$, we can write $\mathscr B=(x-1)b_i(x,y)$ with $b_i$ analytic. On the open rod, $\partial_z\mathscr B=0$ and $\partial_x\rho^2|_{x=1}=2\sigma_i^2(1-y^2)$, so Eq.~\eqref{eq:app-monotonic} gives
\begin{equation}
 b_i(1,y)=\frac{2\mathcal P_i(y)}{\mathcal Q_i(1,y)},\quad \mathcal P_i(y)=P(\bm r)|_{x=1}.
\end{equation}
By analyticity the result extends to the two poles. The positivity of $P(\bm r)$ throughout the rectangles, including the rods, implies that $b_i(1,y)>0$ for $-1\leq y\leq1$.

It follows that the seed axial norm on the horizon is regular, $X|_{H_i}=2\sigma_i^2(1-y^2)E_-^2/b_i(1,y)$. The Harrison factor is positive on the open rod, where $X>0$, and at its poles, where the balance condition applies. Substituting the metric functions into Eq.~\eqref{eq:normalmetric} gives the positive, analytic coefficients
\begin{equation}
 \mathcal A=\frac{\Lambda^2b_i}{E_-^2},\quad \mathcal R=\frac{\Lambda^2E_-^2}{K^2\mathcal Q_i(x+1)}.
\end{equation}
The possible divergent term in $R_{uy}$ is $(4u)^{-1}\partial_y\log[\mathcal R(0,y)/\mathcal A(0,y)]$. Since the magnetic potential and its derivatives in the prolate coordinates are regular on the open rod, the Maxwell source is bounded there. The Einstein equations then require the coefficient of this term to vanish. The ratio $\mathcal A(0,y)/\mathcal R(0,y)$ is therefore constant, and the surface gravity satisfies
\begin{equation}
 \kappa_i^2=\left.\frac{K^2\mathcal P_i}{E_-^4}\right|_{x=1}>0.
\end{equation}
This yields Eqs.~\eqref{eq:kappao} and \eqref{eq:kappac}. With the ingoing coordinate of Sec.~\ref{sec:thermal}, the metric and the magnetic potential extend regularly across the open horizon.

At each horizon pole, both the lapse and the axial norm vanish. To study regularity there, let $z=\alpha$ be a rod endpoint and define $\zeta=\epsilon(z-\alpha)$, with $\epsilon=\pm1$ chosen so that the horizon lies at $\zeta<0$. We introduce
\begin{equation}
 r=\sqrt{\rho^2+\zeta^2},\quad \chi^2=r+\zeta,\quad \eta^2=r-\zeta,\quad \rho=\chi\eta,\quad \zeta=(\chi^2-\eta^2)/2.
\end{equation}
In these coordinates, $\chi=0$ corresponds to the horizon and $\eta=0$ to the adjacent ordinary axis. The potentially singular distance $r$ in $h^2$ is cancelled by the factor $\chi^2+\eta^2=2r$ in $\dd\rho^2+\dd\zeta^2$. Also, $\mathscr B=\chi^2 b$ with $b$ positive and analytic near the pole, as follows from the transverse expansion at the rod. The metric takes the form
\begin{equation}
 \dd s^2=-\chi^2\mathcal A_c\dd t^2+\mathcal C_c(\dd\chi^2+\dd\eta^2)+\eta^2\mathcal D_c\dd\phi^2,
\end{equation}
with positive coefficients analytic in $\chi^2$ and $\eta^2$. Constant surface gravity and the absence of conical singularities on the adjacent axis imply, respectively,
\begin{equation}
 \mathcal A_c(0,\eta)=\kappa_i^2\mathcal C_c(0,\eta),\quad \mathcal D_c(\chi,0)=\mathcal C_c(\chi,0).
\end{equation}
These equalities ensure regularity in the coordinates $(\mathsf X,\mathsf T)=(\chi\cosh\kappa_it,\chi\sinh\kappa_it)$ and $(Y,Z)=(\eta\cos\phi,\eta\sin\phi)$, since $\mathcal A_c-\kappa_i^2\mathcal C_c$ and $\mathcal D_c-\mathcal C_c$ contain factors $\chi^2$ and $\eta^2$, respectively. Subtracting the constant value of $A_\phi$ on the adjacent axis gives a potential proportional to $\eta^2\dd\phi=Y\dd Z-Z\dd Y$, which is also regular. The different gauge choices at the poles of a charged horizon leave $F_{\mu\nu}$ unchanged. Hence, the extension is regular across each horizon, including its poles.

\subsection{Bounds on the magnetic field, geometry and thermodynamic derivatives}

To obtain the pointwise magnetic field bounds, we substitute the compensated horizon functions into Eq.~\eqref{eq:AH} and find
\begin{align}
 \mathcal D_H(cy)\Lambda_H(cy)
 &=\mathcal D_H(0)\Lambda_H(0)(1-y^2)
 +\mathcal D_H(c)\lambda_g^2y^2-B^2(M+c+2d)c^4y^2(1-y^2).
 \label{eq:screeningpolynomial}
\end{align}
The first two terms interpolate between the equatorial and polar values, while $0\leq y^2(1-y^2)\leq1/4$. Thus, a lower bound is the smaller endpoint value minus $B^2(M+c+2d)c^4/4$. The numerator of the rational factor in Eq.~\eqref{eq:pointwisefield} is bounded in magnitude by the larger endpoint value since $(1-y^2)^2+y^4\leq1$. Dividing by the Schwarzschild--Melvin field in Eq.~\eqref{eq:SM}, we obtain
\begin{equation}
 \frac{|b_H(y)|}{|b_H^{\rm SM}(y)|}\leq
 \frac{4c^3\kappa_c(M+c+2d)}{\lambda_g}
 \frac{\max\{\mathcal D_H(0)\Lambda_H(0),\mathcal D_H(c)\lambda_g^2\}(1+B^2R_A^2/4)^2}
 {\left[\min\{\mathcal D_H(0)\Lambda_H(0),\mathcal D_H(c)\lambda_g^2\}-B^2(M+c+2d)c^4/4\right]^2}.
 \label{eq:pointwisebound}
\end{equation}
The lower bound on $\mathcal D_H(cy)\Lambda_H(cy)$ is positive for both configurations used in the pointwise comparisons. At the equator the ratio is understood by continuity. Evaluating the above bound over the corresponding parameter intervals gives $1/200$ and $6\times10^{-4}$ as strict upper bounds for the first solution at $d/a=40$ and the upper turning point, respectively.

The ratio of the azimuthal metric coefficient to that of a round sphere, given in Eq.~\eqref{eq:horizonshape}, is
\begin{equation}
 \frac{g_{\phi\phi}|_{H_c}}{R_A^2(1-y^2)}=\frac{4(M+c+2d)^2c^2[(d+a)^2-c^2y^2][(d-a)^2-c^2y^2]}{R_A^2[\mathcal D_H(cy)\Lambda_H(cy)]^2}.
\end{equation}
The denominator is positive by the preceding argument. The bounds on this ratio and on the Gaussian curvature in Eq.~\eqref{eq:horizonshape} can therefore be reduced to polynomial inequalities in $y^2$ by multiplying by the positive denominators. To establish that the ratio does not exceed unity, we first factor out $1-y^2$ from the relevant polynomial, since the ratio is exactly unity at the poles. We then express the polynomials in the Bernstein basis on $0\leq y^2\leq1$. The basis functions are nonnegative and sum to unity, so the smallest and largest coefficients provide bounds throughout this interval. Using interval bounds on these coefficients yields Eq.~\eqref{eq:almostround} and the corresponding bounds at the upper turning point. The unsigned flux is obtained directly from Eq.~\eqref{eq:exactunsigned} on the same parameter intervals.

For the circular null orbit discussed in Sec.~\ref{sec:screening}, we bound the radial derivative of the impact parameter~\eqref{eq:equatorialLR} at the ends of the interval given there for $\rho_{\rm LR}$. Its sign changes from negative to positive, establishing an orbit at a local minimum of the impact-parameter function. To compare with Schwarzschild--Melvin, we choose its mass parameter to be $R_A/2$. The corresponding impact parameter and circular-orbit condition are
\begin{equation}
 b_{\rm SM}(r)=\frac{r}{[1+B^2r^2/4]^2\sqrt{1-R_A/r}},\quad
 4\left(r-\frac{3R_A}{2}\right)-B^2r^2\left(3r-\frac{5R_A}{2}\right)=0.
 \label{eq:LRreference}
\end{equation}
By enclosing the inner root of the Schwarzschild--Melvin equation and using the interval for the orbit in our solution, we obtain $b_{\rm LR}/b_{\rm SM,LR}>11/10$.

For the thermodynamic derivatives, we evaluate Eq.~\eqref{eq:entropyderivatives} before setting $a=1$, since the outer rod length must be allowed to vary. For the six equilibria in Table~\ref{tab:entropyextrema}, the constraint determinant is positive and $D_cS_{\rm out}<0$. Equations~\eqref{eq:entropysecond} and \eqref{eq:canonicalhessian} then give the signs in the table. The determinant in the marginality condition~\eqref{eq:entropymarginal} equals the constraint determinant times $D_c(\kappa_o-\kappa_c)$, and hence has the same sign as $D_c^2S_{\rm tot}$. The interval test encloses the two marginal roots, with the derivative of this determinant along the compensated curve with respect to $d$ negative at the first root and positive at the second. Thus the second entropy derivative changes sign at both regular configurations.

\bibliographystyle{utphys}
\bibliography{references}

\end{document}